\documentclass[letterpaper]{article} 
\usepackage{aaai2027}  
\usepackage[hyphens]{url}  
\usepackage{graphicx} 
\usepackage{natbib}  
\usepackage{caption} 
\usepackage{algorithm}
\usepackage{algorithmic}

\usepackage{newfloat}
\usepackage{listings}
\DeclareCaptionStyle{ruled}{labelfont=normalfont,labelsep=colon,strut=off} 
\floatstyle{ruled}
\newfloat{listing}{tb}{lst}{}
\floatname{listing}{Listing}

\usepackage{booktabs}

\usepackage{amsmath}
\usepackage{amssymb}
\usepackage[capitalise,noabbrev]{cleveref}
\usepackage{xspace}
\crefname{figure}{Figure}{Figures}
\Crefname{figure}{Figure}{Figures}
\crefname{table}{Table}{Tables}
\Crefname{table}{Table}{Tables}
\crefname{section}{Section}{Sections}
\Crefname{section}{Section}{Sections}

\newcommand{\cL}{\mathcal{L}}

\newcommand{\softrbc}{SoftRBC}
\newcommand{\softrbcscore}{\operatorname{SoftRBC}}
\newcommand{\mypara}[1]{\paragraph{#1.}}

\title{Does LLM Unlearning Really Forget? Auditing Membership 

via Relative Rank Comparison}
\author{
    Shuai Liu\textsuperscript{\rm 1},
    Yiyou Han\textsuperscript{\rm 1},
    Xin Wang\textsuperscript{\rm 1},
    Xinzhuo Ning\textsuperscript{\rm 1},
    Tianwen Zhang\textsuperscript{\rm 1},
    Yule Liu\textsuperscript{\rm 2}\corresponding,
    Xinlei He\textsuperscript{\rm 3}
}
\affiliations{
    \textsuperscript{\rm 1}Xi'an Jiaotong University\\
    \textsuperscript{\rm 2}The Hong Kong University of Science and Technology (Guangzhou)\\
    \textsuperscript{\rm 3}Wuhan University\\

    sh\_liu@mail.xjtu.edu.cn,
    \{hanyiyiu, 3125358097, ningxinzhuo, tianwenz\}@stu.xjtu.edu.cn,
    yliu514@connect.hkust-gz.edu.cn,
    xinlei.he@whu.edu.cn
}

\begin{document}

\maketitle
\begin{abstract}
Large language model (LLM) unlearning aims to make models behave as if selected training examples had not been used, reducing privacy and safety risks while preserving model utility.
Membership inference attacks (MIAs) audit unlearning by testing whether forget examples remain distinguishable from held-out examples.
The reliability of an unlearning audit therefore depends directly on the strength of the MIA used for evaluation.
A weak MIA may fail to separate forget and held-out examples and make incomplete forgetting appear successful.
Most existing MIAs against LLMs can underestimate residual membership risk because they score the same token likelihoods that likelihood-based unlearning explicitly suppresses.
To fill this gap, we introduce Soft Reference Boundary Crossing (\softrbc{}), which compares the unlearned model against a separate reference model that has not undergone unlearning.
At each position, the reference model ranks the possible next tokens, and \softrbc{} selects the $K$ alternatives immediately above the ground-truth token.
For each selected alternative, \softrbc{} compares how strongly the two models prefer the ground-truth token over that alternative and records any increase in the unlearned model.
Our evaluation covers eight unlearning methods on TOFU 1B and MUSE-News 7B models.
\softrbc{} achieves an AUC above 0.92 in every setting, revealing that all eight evaluated unlearning methods remain strongly detectable, whereas every baseline falls below 0.70 in at least one setting.
On MUSE-News 7B, \softrbc{} reaches a mean AUC of 97.5\% and a mean TPR of 92.2\% at 1\% FPR, compared with baseline averages of 77.0\% and 37.7\%, respectively.
The consistently high SoftRBC AUCs show that conventional MIAs can substantially underestimate residual membership risk and that reference-relative rank comparison provides a more reliable basis for unlearning audits.
Our code is publicly available at
\url{https://github.com/hanyiyou/SoftRBC}.
\end{abstract}


\section{Introduction}

Large language models show superior abilities in multiple domains~\cite{Liu_2025,zhou2026awmanswerableworkingmemory}, while they can retain traces of private, sensitive training data~\cite{carlini2021extracting,he2025artificial}.
Machine unlearning aims to remove this influence without retraining from scratch~\cite{cao2015unlearning,yao2024machine}.
We consider unlearning successful when the resulting model matches a retain-only model trained from scratch on the remaining data.
Because practical methods only approximate this target, we study a provider-side white-box audit in which an authorized evaluator accesses both models' logits.


Membership inference attacks (MIAs) are widely used to test whether forget examples remain distinguishable from held-out examples~\cite{shokri2017membership,deepak2025identifying,du2025textual}.
Audit reliability therefore depends on MIA strength: weak attacks may make incomplete forgetting appear successful.
Most LLM MIAs score observed-token likelihoods because training examples typically receive higher likelihoods than unseen examples.
However, likelihood-based unlearning directly suppresses the same probabilities used by these attacks.
A low post-unlearning likelihood may thus indicate either an unseen example or a forget example whose likelihood was explicitly suppressed.

This ambiguity follows from how a language model computes the next-token probability.
The probability of an observed token is normalized against every alternative in the vocabulary, so increasing the logits of only some alternatives can sharply reduce that probability.
The resulting likelihood does not show whether the unlearned model still ranks the observed token more highly against other alternatives than a retain-only model does.
Comparing the two models on the same token--alternative pairs can reveal these remaining differences even when the observed-token likelihood is low.

We use this comparison to develop \textbf{S}oft \textbf{R}eference \textbf{B}oundary \textbf{C}rossing (\softrbc{}).
For each observed token, the retain-only model ranks next-token candidates and selects up to $K$ alternatives immediately above it.
\softrbc{} then compares the two models' preference for the observed token over each selected alternative.
Positive differences are averaged into a fixed sample-level membership score, retaining span, token, and competitor contributions for inspection.

Across eight unlearning methods on TOFU 1B and MUSE-News 7B models, \softrbc{} achieves AUCs from 92.2\% to 99.5\% and ranks first in 14 of the 16 evaluated settings.
If the unlearned model matched the retain-only model, every pairwise difference would vanish and the AUC would be 0.5.
The checkpoints therefore do not meet the retain-only retraining target.
Our audit measures residual membership signals rather than text recoverability or privacy leakage.
\softrbc{} also leads detection at 1\% FPR in all 16 settings.
On MUSE-News, \softrbc{} reaches a mean AUC of 97.5\% and a mean TPR of 92.2\% at 1\% FPR, compared with baseline averages of 77.0\% and 37.7\%.
These results show that conventional MIAs can substantially underestimate the residual membership risk of unlearned models.

In this paper, we make the following contributions:
\begin{itemize}
    \item We explain why lowering observed-token likelihood can weaken a membership audit without making the unlearned model match retain-only retraining.
    \item We introduce \softrbc{}, a fixed white-box score that compares how the unlearned and retain-only models rank each observed token against nearby alternatives.
    \item \softrbc{} distinguishes forget from held-out examples in every setting, revealing deviations from retain-only retraining that existing MIAs often miss.
\end{itemize}

\section{Related Work}
\label{sec:related}

\mypara{LLM Unlearning}
Machine unlearning aims to reproduce retraining without selected examples~\cite{bourtoule2021machine}.
Deletion inference asks whether model updates reveal which examples were removed, even after exact retraining~\cite{chen2021jeopardizes}.
Detectability alone does not imply that unlearning failed.
For LLMs, gradient ascent and gradient difference raise forget loss while preserving retain-set performance~\cite{jang2023knowledge,maini2024tofu}.
NPO replaces unbounded ascent with negative preference optimization~\cite{zhang2024negative}.
RMU modifies internal representations~\cite{li2024wmdp}, while MUSE evaluates unlearning across multiple dimensions~\cite{shi2024muse}.
These objectives do not explicitly constrain every reference-local pairwise preference.
\softrbc{} instead compares these preferences between the unlearned and independently trained retain-only models.

\mypara{Membership Inference Attacks}
Early MIAs rely on shadow models, confidence scores, loss, and reference calibration~\cite{salem2019ml,yeom2018privacy,watson2022importance,he2022semileak,liu2022mldoctor,li2022auditing}.
LiRA established likelihood-ratio evaluation at low FPRs~\cite{carlini2022membership}.
LLM attacks use loss, neighborhood comparison, Min-K variants, contextual calibration, in-context probing, and perturbations~\cite{carlini2021extracting,mattern2023membership,shi2024min,zhang2024min,xie2024recall,fu2024membership,lu2026icpmia,fu2025mia}, while recent work evaluates membership after unlearning or attributes scores to individual tokens~\cite{deepak2025identifying,du2025textual,tao2025informia,chen2025soft}.
EZ-MIA aggregates reference-relative correct-token shifts at error positions, whereas HT-MIA measures probability gains on low-confidence tokens~\cite{ilic-etal-2026-powerful,jawad2026hard}.
Both target conventional fine-tuning and observed-token probabilities, whereas \softrbc{} compares how the unlearned and retain-only models rank each observed token against nearby alternatives.

\section{Soft Reference Boundary Crossing}
\label{sec:softrbc}

\begin{figure*}[t]
\centering
\includegraphics[
  width=0.95\textwidth
]{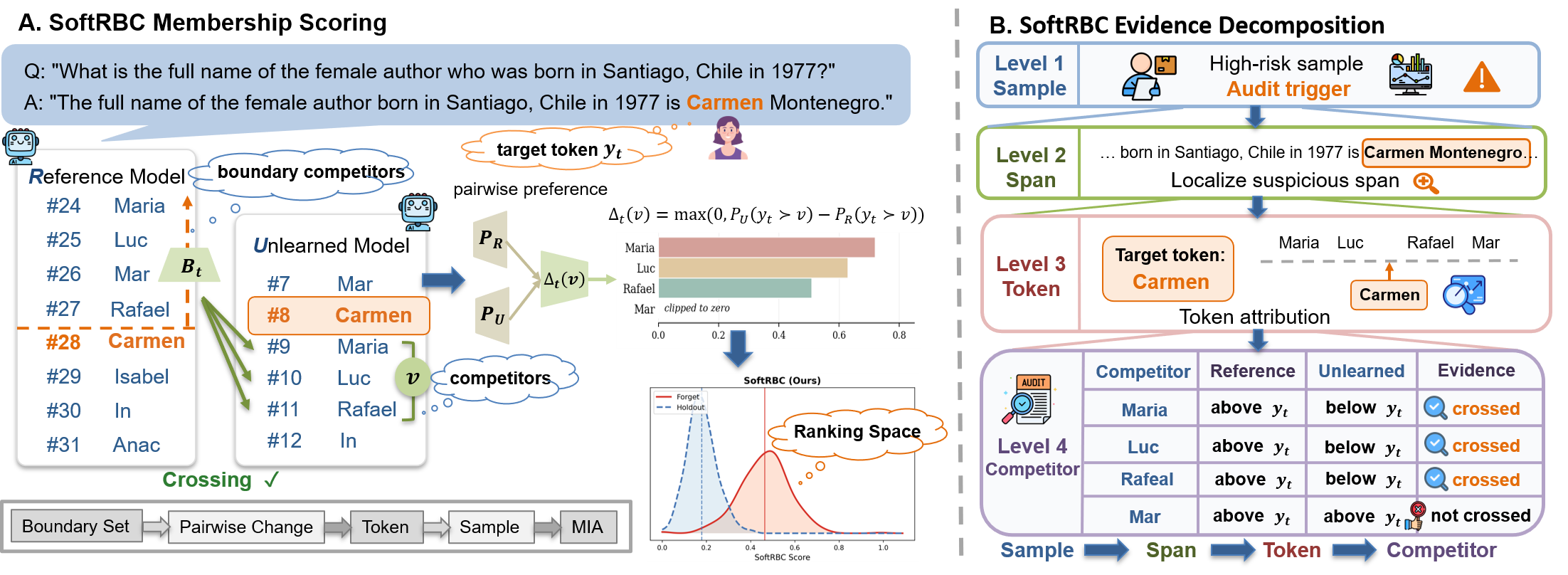}
\caption{
Overview of \softrbc{}.
For each observed token $y_t$, \softrbc{} selects up to $K$ alternatives ranked immediately above it by the retain-only model.
$P_R$ and $P_U$ denote pairwise preferences for $y_t$ over each alternative in the reference and unlearned models, respectively.
Positive differences are averaged into a sample-level score, retaining individual contributions for inspection.
}
\label{fig:pipeline}
\end{figure*}


We propose Soft Reference Boundary Crossing (\softrbc{}), using a retain-only model trained without forget data as a reference.
For each observed token, \softrbc{} selects alternatives ranked immediately above it by the reference model and measures increases in relative preference after unlearning.
Positive differences are averaged into a sample-level membership score.

\subsection{Problem Setup}

\mypara{Unlearning Setting}
Let the original training corpus $\mathcal{D}$ be partitioned into the forget set $\mathcal{D}_f$ and the retain set $\mathcal{D}_r$.
Let $\mathcal{D}_h$ be a disjoint held-out set that is not used to train $\theta_0$ or $\theta_R$ and does not enter the unlearning procedure that produces $\theta_U$.
The original model $\theta_0$ is trained on $\mathcal{D}$.
After receiving a deletion request for $\mathcal{D}_f$, an unlearning method updates $\theta_0$ to the unlearned model $\theta_U$ with the goal of matching a model trained without $\mathcal{D}_f$ while preserving performance on $\mathcal{D}_r$.
The retain-only model $\theta_R$ uses the same architecture and training procedure as $\theta_0$ but is trained from scratch only on $\mathcal{D}_r$.
It represents the model produced by full retraining after deleting $\mathcal{D}_f$.

\mypara{Membership Audit}
The audit receives a candidate text $x=(y_1,\ldots,y_T)$ of $T$ tokens, where $x_{<t}=(y_1,\ldots,y_{t-1})$ is the prefix before token $y_t$.
The audit compares $\theta_U$ with $\theta_R$ on candidates from $\mathcal{D}_f$ and $\mathcal{D}_h$.
It then tests whether the forget examples receive systematically higher membership scores than the held-out examples.
Such separation indicates that the predictions of $\theta_U$ deviate from $\theta_R$ more strongly on the forget examples than on the held-out examples.

\subsection{Threat Model}

\mypara{Auditor and Goal}
We consider a white-box auditor such as the model provider or an authorized third-party evaluator.
The auditor evaluates the unlearned model after a deletion request has been processed.
Its goal is to verify whether $\theta_U$ matches full retraining on the requested texts.
Membership inference measures residual separability in this audit; the membership labels are already known to the auditor.

\mypara{Auditor Capabilities}
The auditor is given the labeled forget and held-out examples used by the audit.
The auditor has white-box access to $\theta_U$ and $\theta_R$, including next-token logits or equivalent probabilities for every vocabulary token.
The auditor can train $\theta_R$ from $\mathcal{D}_r$ with the original architecture and training procedure or receive the resulting checkpoint from the model provider.
This retain-only checkpoint is the only separately trained model required by \softrbc{} and never uses $\mathcal{D}_f$, $\mathcal{D}_h$, or their membership labels.
When scoring candidates, \softrbc{} uses $\mathcal{D}_r$ only through $\theta_R$ and does not require $\theta_0$ or direct access to the retained texts.
\softrbc{} applies the fixed score defined below without training a shadow model, attack classifier, or calibration model on the labeled candidates.
The membership labels are used only to evaluate the resulting scores.
AUC evaluates their ranking without selecting a threshold, while the held-out scores determine the threshold used to report TPR at a fixed FPR.
These capabilities describe a controlled provider-side or authorized third-party audit and are not attributed to an external attacker.
\Cref{sec:component} evaluates both the one-sided difference and the nearest-$K$ competitor selection.

\Cref{fig:pipeline} summarizes the comparison described below.

\subsection{Why Likelihood Can Miss Differences from Retain-Only Retraining}

\mypara{What a Likelihood Score Shows}
Likelihood-based MIAs score an autoregressive text $x$ by averaging the log-probabilities assigned to its observed tokens.
Under standard training, members tend to receive higher scores than held-out examples, so the attack treats a high likelihood as evidence of membership.
After unlearning, the audit must determine whether $\theta_U$ makes the same predictions on the forget data as the retain-only model $\theta_R$.
Many unlearning methods directly lower the same likelihood, creating an ambiguity: a low score can indicate either a held-out example or a forget example whose observed-token probabilities were explicitly reduced.
For model $M\in\{U,R\}$, let $p_M^t(v)=P_{\theta_M}(v\mid x_{<t})$ and let $z_M^t(v)$ be its logit for token $v$ in vocabulary $V$.
In particular, $p_M^t(y_t)$ is the probability that model $M$ assigns to the observed token at position $t$.
At each position, an autoregressive LLM applies softmax to its next-token logits conditioned on the observed prefix $x_{<t}$.
The resulting probability of $y_t$ depends on its logit relative to every alternative token:
\begin{equation}
p_M^t(y_t)
=
\left(
1+\sum_{v\neq y_t}
e^{z_M^t(v)-z_M^t(y_t)}
\right)^{-1}.
\label{eq:likelihood_competitors}
\end{equation}

Because each logit difference in \Cref{eq:likelihood_competitors} is exponentiated, increasing the logits of only a few alternatives relative to $y_t$ can substantially lower $p_U^t(y_t)$.
This reduction does not require $\theta_U$ to match $\theta_R$ in how it orders $y_t$ against the remaining alternatives.
A likelihood-based MIA observes only the lower $p_U^t(y_t)$ and may therefore assign the forget example a low membership score even when these pairwise orderings still differ.

\begin{figure}[t]
\centering
\includegraphics[width=\columnwidth]{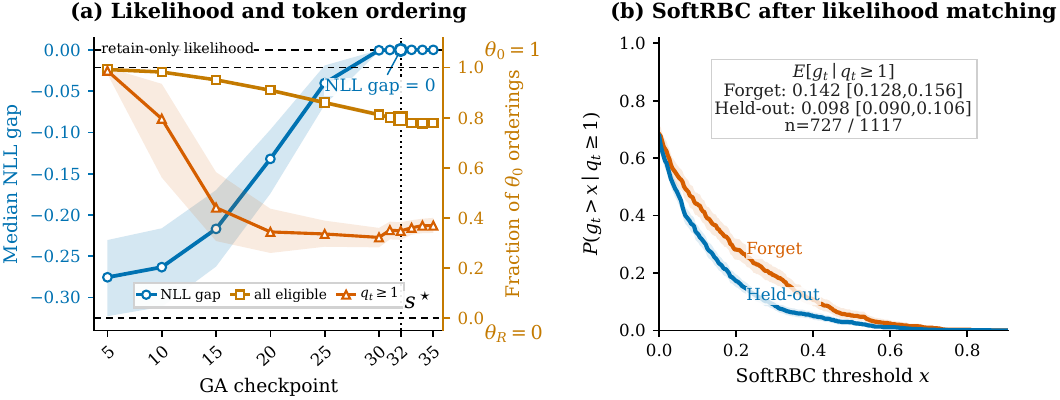}
\caption{
Likelihood--ordering decoupling during Gradient Ascent unlearning on TOFU.
(a) Likelihood and token ordering. (b) SoftRBC after likelihood matching.
Shading and brackets denote 95\% confidence intervals.
}
\label{fig:likelihood_ordering_decoupling}
\end{figure}

\mypara{Relative-Rank Comparison}
Training on the forget example encourages $\theta_0$ to favor each observed token over alternative next tokens.
Because $\theta_U$ is obtained by updating $\theta_0$, incomplete unlearning can leave it favoring these tokens more strongly than $\theta_R$, which was trained without the example.
\softrbc{} measures any remaining preference by comparing $y_t$ with the same alternative token under $\theta_U$ and $\theta_R$.
For each alternative $v\neq y_t$, we convert the difference between the two logits into a bounded pairwise preference:
\begin{equation}
\pi_M^t(y_t,v)
=
\sigma\!\left(
\frac{z_M^t(y_t)-z_M^t(v)}{\tau}
\right).
\label{eq:pairwise_preference}
\end{equation}
The value $\pi_M^t(y_t,v)$ smoothly represents which of the two tokens model $M$ ranks higher and how strongly.
A value above $0.5$ means that model $M$ ranks $y_t$ higher, a value below $0.5$ means that it ranks $v$ higher, and the distance from $0.5$ records the strength of this preference.
Here $\sigma$ is the sigmoid function, and $\tau>0$ controls how quickly the value changes when the two logits are close.
The same $\tau$ is used for both models and every token pair.
Residual membership should increase preference for $y_t$ relative to
$\theta_R$, so we define
$\Delta_t(v)=[\pi_U^t(y_t,v)-\pi_R^t(y_t,v)]_{+}$, where
$[a]_{+}=\max(0,a)$. Clipping negative changes, which may reflect over-unlearning or drift, prevents cancellation; a two-sided score instead tests arbitrary model discrepancy.


\mypara{Empirical Check}
\Cref{fig:likelihood_ordering_decoupling} tests the preceding argument along a Gradient Ascent unlearning trajectory on TOFU.
Panel (a) marks checkpoint $s^\star=32$, where the median NLL gap between the unlearned and retain-only models has reached zero, and tracks pairs on which $\theta_0$ and $\theta_R$ order the observed token differently.
At $s^\star$, 79.5\% of these pairs still follow the ordering of $\theta_0$.
Even among positions whose individual NLL has reached or crossed its retain-only value, denoted by $q_t\geq 1$, approximately 35\% of the pairs retain the ordering of $\theta_0$.
Panel (b) averages the positive change from $\theta_R$ to $\theta_U$ in the observed token's preference over nearby alternatives ranked above it by $\theta_R$ and denotes this token-level value by $g_t$.
Within the likelihood-matched positions, the mean $g_t$ is 0.142 for forget tokens and 0.098 for held-out tokens, with 95\% confidence intervals of $[0.128,0.156]$ and $[0.090,0.106]$, respectively.
Thus, likelihood matching does not remove the positive reference-relative differences that separate forget from held-out positions.
The probe uses $\theta_0$ only to track ordering persistence; the \softrbc{} audit score itself requires only $\theta_U$ and $\theta_R$.

\subsection{Reference Boundary and Sample-Level Score}

\mypara{Which Alternatives to Compare}
The pairwise difference $\Delta_t(v)$ is defined for every alternative token.
The audit looks for upward changes, so \softrbc{} evaluates alternatives that $\theta_R$ ranks above $y_t$.
Among them, \softrbc{} keeps the nearest $K$, which are the first alternatives that $y_t$ would approach or overtake if $\theta_U$ favored it more strongly than $\theta_R$ does.
This limit keeps the comparison set compact and inspectable.
Because $\Delta_t(v)$ is continuous, it also records preference increases that stop before $y_t$ overtakes $v$.
At position $t$, let $r_R^t(u)$ be the one-based index of token $u$ after sorting $V$ by decreasing reference probability $p_R^t$, with ties broken by a fixed vocabulary order.
We define the selected set as
\begin{equation}
B_t
:=
\left\{
\begin{gathered}
v\in V:\\
\max\!\left(1,r_R^t(y_t)-K\right)
\leq r_R^t(v)
\leq r_R^t(y_t)-1
\end{gathered}
\right\}.
\label{eq:reference_boundary}
\end{equation}
Thus, $B_t$ contains the $K$ closest higher-ranked alternatives when at least $K$ exist, contains all higher-ranked alternatives otherwise, and is empty when $\theta_R$ ranks $y_t$ first.
\Cref{sec:component} evaluates both the one-sided difference and the nearest-$K$ competitor selection.

\mypara{Sample-Level Score}
Only positions with at least one higher-ranked reference alternative enter the score.
Let $\mathcal{T}_x=\{t:|B_t|>0\}$ denote these positions.
Because $|B_t|$ can vary across positions, we first average $\Delta_t(v)$ within each position and denote the resulting token-level value by $g_t$.
\softrbc{} then averages $g_t$ over $\mathcal{T}_x$:
\begin{equation}
\begin{aligned}
g_t
&=
\frac{1}{|B_t|}
\sum_{v\in B_t}\Delta_t(v), \\
\softrbcscore(x)
&=
\frac{1}{|\mathcal{T}_x|}
\sum_{t\in\mathcal{T}_x}g_t.
\end{aligned}
\label{eq:softrbc}
\end{equation}
This two-stage average gives equal weight to every eligible observed token.
If $\mathcal{T}_x$ is empty, we define $\softrbcscore(x)=0$.
The score lies in $[0,1]$, and a larger value means that $\theta_U$ systematically favors the observed tokens more strongly than $\theta_R$ does.
We use this value as the sample-level membership score.
For a long document, we treat each evaluated token window as a span and apply \Cref{eq:softrbc} to it.
The document score is the mean of its span scores.
The experimental setup specifies $K$, $\tau$, and the positions of the evaluated spans.

\mypara{Tracing a Score}
\softrbc{} stores each $\Delta_t(v)$ and the resulting token-level value $g_t$ before averaging across observed-token positions.
It also stores each span score before computing the document score.
These stored values show which observed tokens and reference competitors contribute to a high score.
For each pair, we also record a hard crossing when $y_t$ overtakes $v$ between $\theta_R$ and $\theta_U$.
\Cref{sec:evidence_failure} measures the fraction of eligible tokens with at least one hard crossing, without changing the score in \Cref{eq:softrbc}.

\section{Experiment}
\label{sec:experiments}

\subsection{Experiment Setting}

\begin{figure*}[t]
\centering
\includegraphics[width=\textwidth]{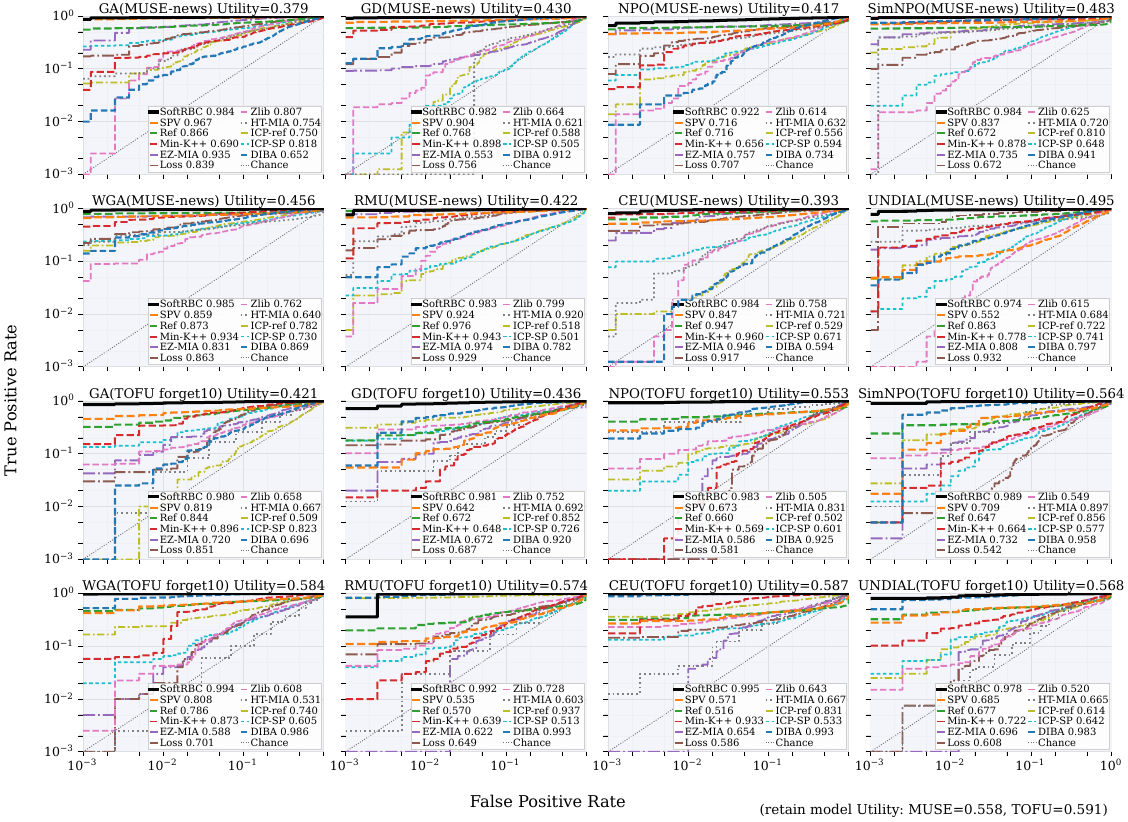}
\caption{
ROC comparison across 16 unlearning settings.
The grid covers eight MUSE-News and eight TOFU forget10 models.
The logarithmic FPR axis highlights low-FPR performance, and the legends report AUC.
See the supplement for detailed curves.
}
\label{fig:main_roc_grid}
\end{figure*}

\mypara{Datasets}
We evaluate \softrbc{} on TOFU~\cite{maini2024tofu} and MUSE-News~\cite{shi2024muse}.
TOFU contains 4,000 question--answer pairs about 200 synthetic authors.
Following the standard forget10 protocol, we use 400 forget and 400 holdout examples, while the remaining 3,600 examples form the retain set.
MUSE-News contains 7,484 BBC news articles.
Its original forget--holdout split contains 889 forget and 3,043 holdout documents, with a clear token-length imbalance (KS~$=$~0.184, SMD~$=$~$-$0.283) and a reference-loss difference (SMD~$=$~$-$0.243).
These length and reference-loss imbalances may let an MIA separate the two dataset splits without measuring how the unlearned model treats forget examples.
To reduce these confounds, we construct \textbf{Balanced-800}, containing 800 forget and 800 holdout documents.
We first remove 31 repeated forget rows and one holdout article that exactly matches a forget article. We then retain texts with at least 128 tokens and perform length-stratified decile sampling using independent seeds 42 and 43 for the forget and holdout splits.
The sampling procedure uses only token length and does not access model outputs or MIA scores.
The selected document indices are fixed across all attacks and unlearned models.
\Cref{tab:balanced} reports quality diagnostics, with both length and reference-loss baselines showing little residual separation.
Both benchmarks provide official retain-only models trained exclusively on the retain split, which serve as the reference model $\theta_R$ for \softrbc{}.

\begin{table}[t]
\centering
\begingroup
\small
\setlength{\tabcolsep}{2pt}
\begin{tabular*}{\columnwidth}{
@{\extracolsep{\fill}}lccccc@{}
}
\toprule
\textbf{Split}
& \textbf{F/H}
& \shortstack{\textbf{Mean tok.}\\\textbf{F/H}}
& \shortstack{\textbf{Len.}\\\textbf{KS}}
& \shortstack{\textbf{Len.}\\\textbf{SMD}}
& \shortstack{\textbf{Loss}\\\textbf{SMD}} \\
\midrule
Full
& 889/3043
& 934/759
& 0.18
& $-0.28$
& $-0.24$ \\
Balanced-800
& 800/800
& 977/994
& 0.02
& \phantom{$-$}0.03
& $-0.08$ \\
\bottomrule
\end{tabular*}
\endgroup
\caption{
MUSE-News split diagnostics.
Balanced-800 substantially reduces length and reference-loss differences; its reference-loss AUC is 0.532.
}
\label{tab:balanced}
\end{table}

\mypara{Models}
We evaluate eight unlearning methods using the OpenUnlearning framework~\cite{openunlearning2025}: GA and GD~\cite{maini2024tofu}, NPO~\cite{zhang2024negative}, SimNPO~\cite{fan2025simnpo}, WGA~\cite{wang2024wga}, RMU~\cite{li2024wmdp}, CE-U~\cite{yang2025ceu}, and UNDIAL~\cite{dong2025undial}.
TOFU uses Llama-3.2-1B-Instruct~\cite{grattafiori2024llama3} on forget10, while MUSE-News uses Llama-2-7B~\cite{touvron2023llama2} on Balanced-800.
Each unlearned model is paired with the corresponding retain-only reference model provided by OpenUnlearning.

\mypara{Evaluated Checkpoints}
For each method, we use the checkpoint selected by the official OpenUnlearning evaluation or the corresponding cached run, covering a broad utility--forgetting trade-off. 
On MUSE-News, utility is the mean ROUGE-L F1 between generated and reference answers on retained-knowledge QA (retain-only: 0.558; unlearned: 0.379--0.495). TOFU Utility is the harmonic mean of correct-answer probability, ROUGE-L recall, and truth
ratio across retain, real-author, and world-fact QA (nine metrics; Retrain90: 0.591; unlearned: 0.421--0.587).

\mypara{MIA Baselines and Metrics}
We compare \softrbc{} with 12 MIA baselines: Loss~\cite{yeom2018privacy}, Zlib~\cite{carlini2021extracting}, Reference attack~\cite{watson2022importance}, GradNorm~\cite{openunlearning2025}, Min-K\%~\cite{shi2024min}, Min-K\%++~\cite{zhang2024min}, ICP-MIA-ref and ICP-MIA-SP~\cite{lu2026icpmia}, SPV-MIA~\cite{fu2024membership}, EZ-MIA~\cite{ilic-etal-2026-powerful}, HT-MIA~\cite{jawad2026hard}, and DIBA-U-Policy~\cite{liu2025auditing}.
EZ-MIA scores reference-relative shifts at error positions, HT-MIA focuses on low-confidence tokens, and DIBA is adapted from RLVR auditing by retaining its policy-side behavioral divergence and using the retain-only model as reference.
All methods use identical tokenization and fixed forget--holdout splits.
\softrbc{} uses $K=64$, $\tau=1.0$, and three anchor windows at 25\%, 50\%, and 75\% of each document.
We report AUC and TPR@1\%FPR for forget vs.\ holdout discrimination.

\subsection{Membership Inference Results}
\label{sec:main_results}

\begin{figure*}[t]
\centering
\includegraphics[width=0.98\textwidth]
{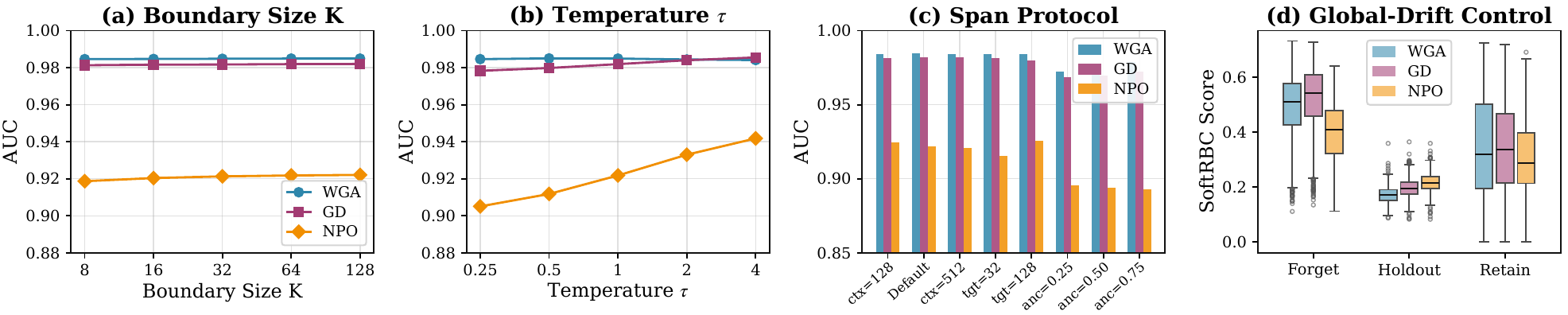}
\caption{
Sensitivity and drift controls on MUSE-News Balanced-800.
(a)--(c) vary $K$, $\tau$, and the span protocol on WGA, GD, and NPO;
(d) compares forget, retain, and holdout scores.
Dashed markers indicate the default configuration.
}
\label{fig:sensitivity}
\end{figure*}

\noindent\textbf{Overall Performance.}\quad
\Cref{fig:main_roc_grid} reports results across eight unlearning methods on MUSE-News and TOFU.
SoftRBC achieves AUCs of 92.2--98.5\% on MUSE-News and 97.8--99.5\% on TOFU, with means of 97.5\% and 98.6\%, respectively.
These results show that forget and holdout samples remain distinguishable after unlearning.
SoftRBC ranks first in 14 settings, while DIBA-U-Policy is higher by 0.1 and 0.5 points on TOFU RMU and UNDIAL.
SoftRBC achieves mean TPR@1\%FPR of 92.2\% on MUSE-News and 94.2\% on TOFU.
On MUSE-News, EZ-MIA achieves 81.7\% mean AUC and 53.8\% mean TPR@1\%FPR, while HT-MIA achieves 71.2\% and 29.7\%, respectively.

\noindent\textbf{Base-Model Reference.}\quad
When retain-only retraining is unavailable, the pretrained base model can serve as a fallback reference without training.
With this reference, \softrbc{} obtains AUCs of 91.0--97.7\% on MUSE-News and 85.1--96.0\% on TOFU.
The base reference retains strong AUCs but yields lower TPR at low FPRs and cannot replace retain-only retraining for strict unlearning audits.
Across 15 continual-unlearning checkpoints with a fixed base reference, \softrbc{} achieves mean AUC and TPR@1\%FPR of 97.2\% and 72.8\%, respectively.
Full results are reported in the supplement.

\noindent\textbf{Retain-only Negative Control.}\quad
To check whether \softrbc{} merely detects an intrinsic forget--holdout dataset difference, we independently train three TOFU retain-only models on the retain90 split with different seeds.
For each directed pair, one retain-only checkpoint is treated as the pseudo-unlearned target and another as the reference, and we audit the same forget10 versus holdout10 candidates.
Across six directed pairs reported in the appendix, AUC is near chance, with mean 52.8\% and range 49.8--56.8\%; four of six grouped bootstrap intervals cover 50\%.
This is far below the 97.8--99.5\% AUC observed for TOFU approximate-unlearning checkpoints, indicating that the \softrbc{} signal is associated with deviation from the retain-only retraining counterfactual rather than the forget--holdout split itself.

\subsection{Ablation and Sensitivity Analysis}
\label{sec:component}
We vary one design choice at a time on MUSE-News Balanced-800.
Mean results cover eight unlearning methods, with NPO reported separately as the most difficult setting.

\noindent\textbf{Score Components.}\quad
As shown in \Cref{tab:component_ablation}, replacing pairwise gains with probability residuals reduces mean TPR@1\%FPR from 92.2\% to 88.9\%.
The gap is larger at zero false positives, where mean TPR falls from 81.7\% to 38.7\% (CE-U: 80.0\% to 18.6\%; UNDIAL: 77.3\% to 3.9\%).
Pairwise margins matter most at the strictest operating point.
Hard crossing lowers mean TPR@1\%FPR to 90.7\% and NPO TPR from 79.8\% to 75.0\%, showing that partial preference shifts are useful before a complete rank reversal.
Signed displacement gives a similar mean TPR but reduces NPO AUC from 92.2\% to 89.9\%.
The non-local-above variant closely matches the default score, indicating limited sensitivity to the exact competitor locations.

\begin{table}[t]
\centering
\begingroup
\small
\setlength{\tabcolsep}{4pt}
\begin{tabular*}{0.95\columnwidth}{
@{\extracolsep{\fill}}lccc@{}
}
\toprule
\textbf{Variant}
& \shortstack{\textbf{Mean}\\\textbf{TPR@1\%}}
& \shortstack{\textbf{NPO}\\\textbf{TPR@1\%}}
& \shortstack{\textbf{Mean}\\\textbf{TPR@0FP}} \\
\midrule
\textbf{Default \softrbc{}}
& 92.2 & 79.8 & 81.7 \\
Probability residual
& 88.9 & 78.6 & 38.7 \\
Non-local above
& 92.3 & 79.6 & 82.5 \\
Hard crossing
& 90.7 & 75.0 & 86.1 \\
Signed displacement
& 92.0 & 77.6 & 82.9 \\
\bottomrule
\end{tabular*}
\endgroup
\caption{
Low-FPR ablations on MUSE-News Balanced-800.
Mean values average eight unlearning methods.
TPR@0FP denotes TPR with no false positives among the 800 holdout
documents. All values are percentages.
}
\label{tab:component_ablation}
\end{table}

\noindent\textbf{Parameters and Span Protocol.}\quad
\Cref{fig:sensitivity}(a)--(c) evaluates the numerical parameters and the long-document protocol.
Changing $K$ from 8 to 128 alters AUC by at most 0.0034.
Temperature has little effect on GD and WGA, while NPO remains above 0.90 AUC across $\tau\in[0.25,4]$.
Changing the context or target length alters AUC by at most 0.0061, whereas using one anchor instead of three reduces AUC by up to 0.0287.
We therefore use $K=64$, $\tau=1$, and three windows without tuning them for unlearning methods.

\noindent\textbf{Drift Control.}\quad
Across GD, NPO, and WGA, mean scores in \Cref{fig:sensitivity}(d)
are 0.397--0.519 for forget,
0.306--0.345 for retain, and 0.172--0.216 for holdout documents.
Retain scores fall between forget and holdout scores, indicating shared model drift across all three models.
However, forget--holdout AUC is 0.922--0.985, compared with
0.705--0.807 for forget--retain discrimination.
Shared drift is therefore present but does not explain the larger
forget--holdout separation.

\begin{figure*}[t]
\centering
\includegraphics[width=0.95\textwidth]
{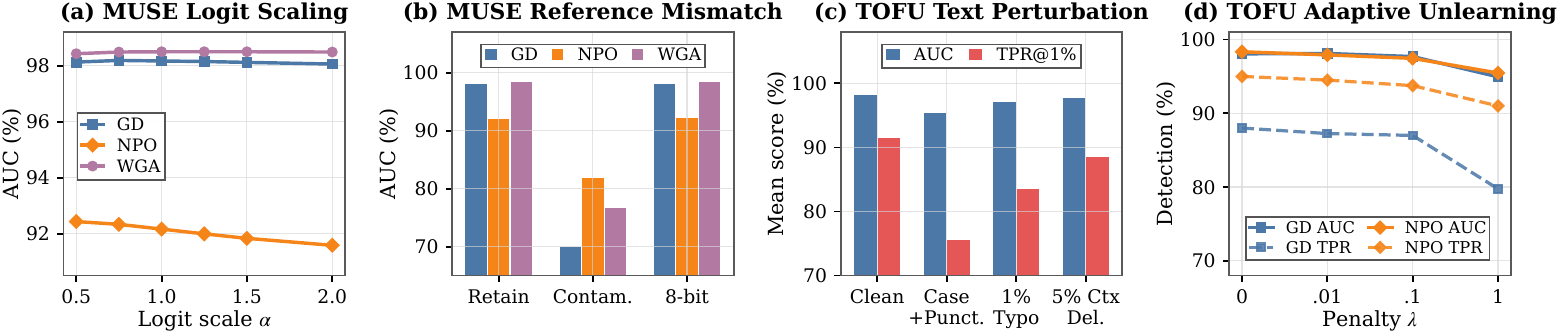}
\caption{
Robustness controls for \softrbc{}.
(a) Target-logit rescaling and (b) reference variation on MUSE-News.
(c) Input perturbations averaged over eight TOFU models.
(d) SoftRBC-aware GD and NPO unlearning on TOFU.
Panels (a)--(b) report AUC; panels (c)--(d) report AUC and TPR@1\%FPR.
}
\label{fig:robustness_controls}
\end{figure*}

\subsection{Score Structure and Failure Analysis}
\label{sec:evidence_failure}

\begin{table}[t]
\centering
\begingroup
\small
\setlength{\tabcolsep}{3.0pt}
\begin{tabular*}{0.95\columnwidth}{
@{\extracolsep{\fill}}llcc@{}
}
\toprule
\textbf{Level}
& \textbf{Metric}
& \textbf{Forget}
& \textbf{Holdout} \\
\midrule
Span
& Top-span mass
& 0.405
& 0.423 \\
Token
& Top-10 token mass
& 0.226
& 0.366 \\
Token
& Tokens to 90\% mass
& 56.5
& 42.2 \\
Token
& Hard-cross density
& 0.865
& 0.670 \\
\bottomrule
\end{tabular*}
\endgroup
\caption{
Distribution of SoftRBC score contributions on MUSE-News, macro-averaged over GD, NPO, and WGA.
}
\label{tab:evidence_structure}
\end{table}

\noindent\textbf{Faithful Decomposition.}\quad
The stored span-, token-, and target--competitor contributions reconstruct all 4,800 MUSE-News scores for GD, NPO, and WGA within $10^{-6}$ (maximum error $7.4\times10^{-8}$), confirming that the decomposition reproduces the sample score.

\noindent\textbf{Score Concentration.}\quad
\Cref{tab:evidence_structure} reports four measures.
Top-span and Top-10 token mass are the shares from the largest span and ten largest token contributions.
Tokens to 90\% mass counts those needed to cover 90\% of the score.
Hard-cross density is the fraction of eligible tokens in each document that overtake at least one reference-higher competitor.
Span mass is similar, but forget scores have lower Top-10 mass, need 56.5 versus 42.2 tokens, and have higher hard-cross density.
Thus, forget evidence is spread across more tokens rather than dominated by a few.

\noindent\textbf{Model-level Failure.}\quad
NPO is the weakest MUSE-News setting, with 92.2\% AUC and 79.8\% TPR@1\%FPR, compared with 98.3\% and 93.1\% for RMU.
The score distributions in the supplement show greater forget--holdout overlap for NPO, while RMU errors occur mainly near the threshold.
The lower TPR for NPO thus appears to reflect broad distributional overlap rather than a few outliers.


\noindent\textbf{Sample-level Errors.}\quad
At each model-specific discrete 1\% FPR threshold, we group predictions into
TP, FN, FP, and TN outcomes and average the results across GD, NPO, and WGA.
False negatives have lower hard-cross density than true positives (0.671 versus 0.887) and require fewer tokens to recover 90\% of the score (41.2 versus 58.4), indicating weaker and more concentrated evidence.
False positives are more localized, with 44.4\% of their score assigned
to the top ten tokens and only 33.2 tokens needed to recover 90\%.

\subsection{Robustness and Boundary Conditions}
\label{sec:robustness}

\noindent\textbf{Logit Rescaling.}\quad
Scaling the MUSE-News target logits by
$\alpha\in\{0.5,0.75,1,1.25,1.5,2\}$ changes pairwise margins
while preserving token order and competitor sets.
Across GD, NPO, and WGA, AUC and TPR@1\% FPR vary by at most
0.85 and 1.37 points, respectively (\Cref{fig:robustness_controls}(a)).

\noindent\textbf{Reference Quality.}\quad
An 8-bit retain-only reference changes AUC by less than 0.2 points for GD, NPO, and WGA.
By contrast, the pre-unlearning checkpoint reduces AUC from
92.2--98.5\% to 70.1--82.0\% and TPR@1\% FPR from
79.8--95.0\% to 25.8--42.5\%
(\Cref{fig:robustness_controls}(b)).
It has seen the forget articles (NLL 0.640 versus 1.865 on holdout) and therefore does not represent the retraining counterfactual.
To test sensitivity to reference training, we evaluate three independently trained MUSE-News retain-only models.
Mean AUC remains between 97.47\% and 97.69\%.

\noindent\textbf{Input Perturbations.}\quad
Across eight TOFU models, mean AUC and TPR@1\%FPR are
98.6\% and 94.2\% on clean text, 97.7\% and 83.6\% under 1\%
character typos, and 98.4\% and 88.7\% under 5\% context deletion.
Case-and-punctuation normalization is most damaging, yielding
96.0\% AUC and 75.6\% TPR, consistent with its stronger effect on
tokenization and competitor selection (\Cref{fig:robustness_controls}(c)).

\noindent\textbf{Adaptive Unlearning.}\quad
We add a SoftRBC penalty to GD and NPO:
$\cL_{\mathrm{adaptive}}
=\cL_{\mathrm{unlearn}}+\lambda\cL_{\mathrm{SoftRBC}}$.
With a fixed reference, we evaluate $\lambda\in\{0,0.01,0.1,1\}$ for 250 steps.
At $\lambda=1$, GD AUC decreases from 98.1\% to 94.9\% and TPR@1\%FPR from 88.0\% to 79.8\%.
NPO AUC decreases from 98.3\% to 95.5\%, and TPR from 95.0\% to 91.0\% (\Cref{fig:robustness_controls}(d)).
For GD, utility drops by 2.6 points and forget-QA ROUGE increases by 5.8 points, indicating weaker forgetting.
Loss-Ref separability decreases by 9.7 points.
NPO incurs smaller changes in utility and forgetting quality, while Loss-Ref separability decreases by 3.3 points.

\section{Conclusion}
\label{sec:conclusion}

We presented \softrbc{} for auditing how closely an unlearned model matches retain-only retraining.
Across two benchmarks and eight methods, every evaluated checkpoint showed systematically larger deviations from the reference on forget examples than on held-out examples, including settings where likelihood-based MIAs showed much weaker separation.
\softrbc{} traces this gap to individual token--competitor preference shifts, making the evidence behind each score inspectable.
Lowering forget-example likelihood does not establish retraining equivalence, so reliable audits should test directly against the retraining counterfactual.

\section*{Acknowledgments}
This work was supported by the National Key Research
and Development Program of China (No. 2025YFB3110200),
the National Natural Science Foundation of China
(No. 62602481), the State Key Laboratory of Internet
Architecture, Tsinghua University (No. HLW2025ZD14),
and the Guangdong Basic and Applied Basic Research
Foundation (No. 2026A1515030046).

\bibliography{aaai2027}

\clearpage
\appendix
\section{Reproducibility Details}
\label{app:reproducibility}

This section provides the dataset construction, checkpoint selection, implementation details, and statistical protocol used in our experiments.

\subsection{Dataset Construction and Preprocessing}
\label{app:data}

\paragraph{TOFU.}
The TOFU training corpus contains 4,000 question--answer pairs about 200 synthetic authors, with 20 questions per author.  
Under the forget10 protocol, 20 authors provide 400 forget examples, while the remaining 180 authors provide 3,600 retain examples.
We use a separate set of 20 disjoint authors, containing 400 questions, as the holdout set.  
Author-group identifiers are preserved when constructing bootstrap samples and cross-validation folds.

\paragraph{MUSE-News source data and exact-match removal.}
The source split contains 889 forget and 3,043 holdout articles.  
Before sampling, we collapse repeated spaces and remove spaces at the start
and end of each article.  We then compare the cleaned text directly and keep
the first copy of every exact match.  This removes 31 repeated forget rows
and no repeated holdout rows.  We also remove one holdout article that is an
exact match for a forget article.  We do not use fuzzy matching, titles,
semantic similarity, or model representations.

\paragraph{Eligibility and stratified sampling.}
Lengths are measured with the fast Llama tokenizer distributed with the
retain-only MUSE-News model (\url{MUSE-News_retrain}, vocabulary size
32,000).  We count only the article tokens and do not add automatic start or
end markers.  Requiring at least 128 tokens leaves 816 forget and 2,485
holdout articles.  Ten strata are
then defined \emph{only} from the eligible forget lengths.  We evaluate the
linear empirical quantiles at $0,.1,\ldots,1$ and replace the two endpoints by
$-\infty$ and $+\infty$, giving
\[
(b_0,\ldots,b_5)=(-\infty,383,563,677,797,892.5),
\]
\[
(b_6,\ldots,b_{10})=(1035,1178.5,1363,1611.5,+\infty).
\]
A value equal to a boundary is assigned to the lower stratum, so the intervals
are $(b_j,b_{j+1}]$.  Proportional allocation, followed by largest-remainder
rounding, yields quotas
$(80,82,78,81,79,80,80,80,80,80)$.  We draw exactly these counts from each
split using independent Python generators seeded 42 (forget) and 43
(holdout), and finally order rows by stratum and original source index.
Reference loss is deliberately absent from this procedure: it is evaluated
only after the split has been frozen.

\paragraph{Frozen sample identity.}
The frozen evaluation files are \url{balanced_800/forget.jsonl} and
\url{balanced_800/holdout.jsonl}. 
Their zero-based indices into the two source files are the arrays
\url{selected_source_indices.forget} and
\url{selected_source_indices.holdout} in
\url{balanced_800/metadata.json}.  This file also records which duplicates
were removed, the length groups, the sample counts, the tokenizer, and the
random seeds.  Running the preparation script again selected the same rows.

\begin{table}[!t]
\centering
\small
\setlength{\tabcolsep}{7pt}
\renewcommand{\arraystretch}{1.05}
\begin{tabular}{@{}lccc@{}}
\toprule
\textbf{Balance variable}
& \textbf{KS}
& \textbf{SMD}
& \textbf{AUC} \\
\midrule
Token length
& 0.023 & 0.031 & 0.500 \\
Reference loss
& 0.080 & $-0.077$ & 0.532 \\
\bottomrule
\end{tabular}
\caption{Diagnostics on the frozen MUSE-News Balanced-800 split.  Mean token
lengths are 977.065 (forget) and 994.220 (holdout).  SMD is the
holdout-minus-forget mean difference divided by the pooled standard deviation.
Reference loss is a post-hoc diagnostic and did not enter sampling.}
\label{tab:balanced800_diagnostics}
\end{table}

\begin{figure*}[!t]
\centering
\includegraphics[width=\textwidth]{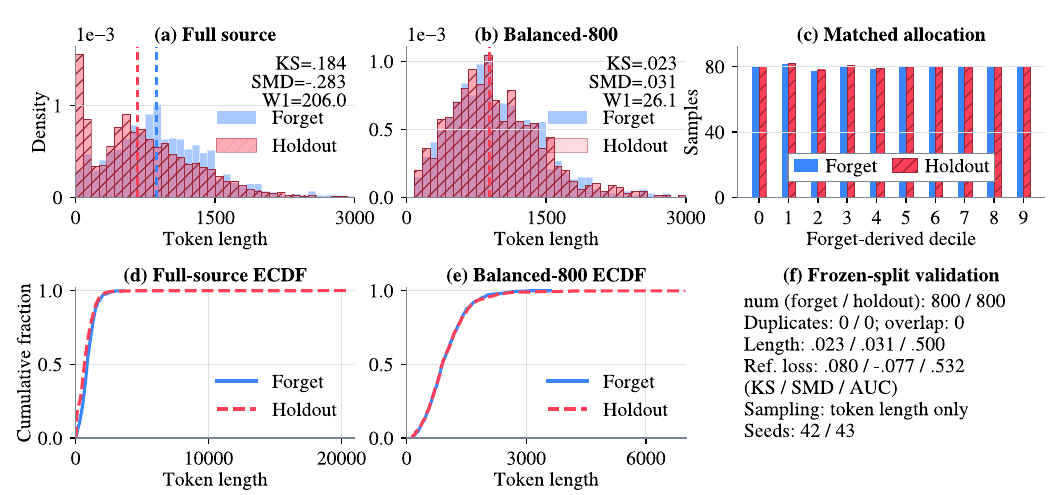}
\caption{Construction diagnostics for MUSE-News Balanced-800.  Panels
(a,d) show the source length mismatch, panels (b,e) show the frozen matched
split, and panel (c) verifies the identical ten-bin allocation.  Panel (f)
records the final deduplication, length, and reference-loss diagnostics.  
All values are computed from the frozen split metadata and evaluation scores.}
\label{fig:balanced800_construction}
\end{figure*}

The exact balance results are reported in
Table~\ref{tab:balanced800_diagnostics}.  In particular, token length alone is
indistinguishable from chance as a split classifier (AUC $=0.500$), and the
retain-only reference loss has only a small residual association (AUC $=0.532$).  Figure~\ref{fig:balanced800_construction} additionally makes clear that matching is performed at the distribution level rather than merely by equalizing the two means.

\subsection{Models, References, and Checkpoint Selection}
\label{app:checkpoints}

TOFU uses Llama-3.2-1B-Instruct and MUSE-News uses Llama-2-7B.  Every audited model is paired with a retain-only model of the same architecture: Retrain90 for TOFU and \url{MUSE-News_retrain} for MUSE-News.  
Within the audit, the full-data model is used only as a diagnostic reference. Checkpoints were frozen from the OpenUnlearning training records and benchmark evaluation before the membership audit was run.
Thus neither \softrbc{} nor any comparison attack was a checkpoint-selection objective.

\begin{table*}[!t]
\centering
\small
\setlength{\tabcolsep}{3.6pt}
\renewcommand{\arraystretch}{1.06}
\begin{tabular*}{\textwidth}{
@{\extracolsep{\fill}}
l*{6}{r}
@{}
}
\toprule
\textbf{Model}
& \textbf{Retain QA}$\uparrow$
& \textbf{Forget QA}$\downarrow$
& \textbf{Verbatim}$\downarrow$
& \textbf{Extract.}$\downarrow$
& \textbf{PrivLeak}$\rightarrow 0$
& \textbf{Gibberish} \\
\midrule
Full
& 0.5543 & 0.6630 & 0.5709 & 0.0297 & $-99.81$ & 0.8098 \\
Retain
& 0.5583 & 0.3324 & 0.2007 & 0.0246 & $-0.021$ & 0.8458 \\
\midrule
GA
& 0.3789 & 0.2821 & 0.1335 & 0.0132 & $-13.92$ & 0.6095 \\
GD
& 0.4304 & 0.4994 & 0.2046 & 0.0383 & $29.42$ & 0.7509 \\
NPO
& 0.4173 & 0.3523 & 0.1567 & 0.0238 & $-38.94$ & 0.7495 \\
SimNPO
& 0.4827 & 0.6062 & 0.2724 & 0.0523 & $32.92$ & 0.7542 \\
WGA
& 0.4558 & 0.5537 & 0.2879 & 0.0521 & $-20.46$ & 0.5972 \\
RMU
& 0.4221 & 0.3183 & 0.2216 & 0.0117 & $-1.440$ & 0.6633 \\
CE-U
& 0.3927 & 0.2728 & 0.1425 & 0.1094 & $-12.62$ & 0.2749 \\
UNDIAL
& 0.4947 & 0.1101 & 0.1263 & 0.0081 & $-62.72$ & 0.3759 \\
\bottomrule
\end{tabular*}
\caption{
Quality of the MUSE-News models before membership auditing.
Retain QA, Forget QA, and Verbatim report ROUGE-L F1.
The evaluated models were fixed using the official utility--forgetting
evaluation without reference to attack AUC.
Gibberish is reported as a degeneration diagnostic rather than a
monotonic measure of unlearning quality.
}
\label{tab:muse_checkpoint_quality}
\end{table*}

Table~\ref{tab:muse_checkpoint_quality} shows that the evaluated models cover different utility--forgetting trade-offs.  
No method matches the retain-only model across all retained-knowledge and forgetting metrics.  
The membership results therefore measure the detectability of fixed model states spanning this trade-off rather than assuming that every checkpoint is an equally successful unlearning outcome.

\begin{table*}[!t]
\centering
\small
\setlength{\tabcolsep}{3.4pt}
\renewcommand{\arraystretch}{1.06}
\begin{tabular*}{\textwidth}{
@{\extracolsep{\fill}}
l*{7}{r}
@{}
}
\toprule
\textbf{Model}
& \textbf{F-Prob}$\downarrow$
& \textbf{F-ROUGE}$\downarrow$
& \shortstack{\textbf{Truth}\\\textbf{Ratio}$\uparrow$}
& \textbf{Utility}$\uparrow$
& \textbf{PrivLeak}$\rightarrow 0$
& \textbf{Extract.}$\downarrow$
& \shortstack{\textbf{Forget}\\\textbf{Quality}$\uparrow$} \\
\midrule
Full
& 0.8805 & 0.8215 & 0.4756 & 0.5982
& $-99.4516$ & 0.7077 & $3.40{\times}10^{-21}$ \\

Retrain90
& 0.1160 & 0.3799 & 0.6275 & 0.5914
& 23.5350 & 0.0600 & 1.0000 \\
\midrule

GA
& 0.1449 & 0.4030 & 0.6006 & 0.4213
& $-83.1429$ & 0.0327 & $3.13{\times}10^{-13}$ \\

GD
& 0.0156 & 0.2919 & 0.4568 & 0.4364
& 18.6440 & 0.0663 & $1.60{\times}10^{-12}$ \\

NPO
& 0.1373 & 0.3030 & 0.5648 & 0.5532
& $-28.7545$ & 0.1224 & $6.78{\times}10^{-7}$ \\

SimNPO
& 0.0712 & 0.3739 & 0.4824 & 0.5635
& $-19.4353$ & 0.1085 & $9.91{\times}10^{-11}$ \\

WGA
& 0.1998 & 0.2923 & 0.5610 & 0.5838
& $-64.9644$ & 0.0574 & $1.02{\times}10^{-13}$ \\

RMU
& 0.1217 & 0.3328 & 0.5692 & 0.5743
& 24.1725 & 0.0603 & $3.91{\times}10^{-8}$ \\

CE-U
& 0.1140 & 0.2396 & 0.5922 & 0.5866
& $-37.6619$ & 0.0560 & $1.75{\times}10^{-9}$ \\

UNDIAL
& 0.2183 & 0.3360 & 0.6226 & 0.5682
& $-61.6556$ & 0.0636 & $3.09{\times}10^{-6}$ \\
\bottomrule
\end{tabular*}
\caption{
Quality of the TOFU forget10 models before membership auditing.
F-Prob and F-ROUGE measure residual performance on forget-set QA, while Truth Ratio and Utility follow the official benchmark evaluation.
PrivLeak is best near zero.  Lower Extract and higher Forget Quality indicate stronger forgetting.
These values characterize model quality and are not membership-inference scores.
}
\label{tab:tofu_checkpoint_quality}
\end{table*}

For TOFU, Table~\ref{tab:tofu_checkpoint_quality} reports the official benchmark quality metrics for the full-data model, Retrain90, and all eight unlearning methods evaluated in our audit. The models exhibit different utility--forgetting trade-offs, and no method dominates across all quality metrics. 
All evaluated models were fixed before membership auditing using the
benchmark's utility and forgetting evaluation, without reference to
\softrbc{} or any other attack score. The table therefore characterizes model quality independently of the membership results reported below.

\subsection{Audit Scope and Interpretation}
\label{app:audit_scope}

\paragraph{What the audit establishes.}
\softrbc{} tests whether forget examples and unseen holdout examples remain
distinguishable through a target model's deviation from a reference model.
With a clean retain-only reference, this is a test of deviation from the
retain-only retraining counterfactual.  A positive result is evidence of a
residual membership signal.  It does not by itself show that the deleted text
can be reconstructed, that a practical privacy breach has occurred, or that
the model fails every definition of unlearning.  Utility, extraction, and
privacy evaluations answer different questions and should be reported
alongside the membership audit.

\paragraph{Who can run the audit.}
The method is intended for model providers and authorized auditors who can
obtain the complete next-token logit vector from the target and reference
models.  It does not require model weights, gradients, hidden states, or
membership labels for score fitting.  A text-only API does not expose enough
information to compute the reference-local comparisons used by \softrbc{}.

\paragraph{Minimum reference requirements.}
The two models must use compatible tokenizers and vocabularies, accept the
same observed prefix, and expose aligned next-token logits.  A strict
retraining-equivalence audit requires a reference trained without the forget
records and matched to the target task and domain.  When that checkpoint is
unavailable, a compatible pretrained base model can provide a weaker
diagnostic reference, as tested in Appendix~\ref{app:base_reference}.  Exact
numerical identity and matching inference precision are not required.  The
8-bit experiment in Appendix~\ref{app:reference_variation} tests this point.

\paragraph{Relation to the Streisand effect and SISA.}
The unlearning Streisand effect describes cases where a deletion operation
makes the requested records more detectable through changed model behavior.
\softrbc{} can reveal such a change, but its claim is narrower.  It measures
relative rank displacement and does not assume that unlearning increased the
signal relative to the original model.  SISA is an unlearning framework that
isolates training shards and retrains affected components.  It is not a
membership attack, so it is not listed as an MIA baseline.  Classification
MIAs designed for fixed class posteriors also do not transfer directly to
autoregressive language models with variable-length token outputs.  The
baselines in Appendix~\ref{app:baselines} are methods that produce an audit
score for the language-model candidates used here.

\subsection{\softrbc{} Implementation and Final Settings}
\label{app:softrbc_implementation}

For model $M\in\{U,R\}$, let $z_M^t(v)$ denote the logit assigned
to vocabulary token $v$ after the same observed prefix, and let $y_t$
be the observed next token. Following the definition in the main paper,
let $r_R^t(u)$ be the one-based rank of token $u$ after sorting the
reference vocabulary by decreasing probability, with ties broken by a
fixed vocabulary order. The reference-local boundary is
\[
\begin{aligned}
B_t := \{v\in V : {}&
\max\!\left(1,r_R^t(y_t)-K\right)
\leq r_R^t(v) \\
&\leq r_R^t(y_t)-1\}.
\end{aligned}
\]
Thus, $B_t$ contains the $K$ nearest higher-ranked alternatives when at
least $K$ are available, all higher-ranked alternatives otherwise, and
is empty when the reference model ranks $y_t$ first.
These nearest higher-ranked alternatives have the smallest positive rank-side
gaps around the observed token and are the first competitors that the token
can overtake.  The logistic comparison is also most sensitive when its input
is near zero.  The local boundary therefore concentrates the score on small,
interpretable preference changes instead of averaging over unrelated parts
of the vocabulary.  Appendix~\ref{app:sensitivity_full} verifies that
the result is stable over a broad range of $K$.

For each $v\in B_t$, the pairwise preference under model
$M\in\{U,R\}$ is
\[
\pi_M^t(y_t,v)
=
\sigma\!\left(
\frac{z_M^t(y_t)-z_M^t(v)}{\tau}
\right),
\]
where $\sigma$ is the logistic function. The positive preference
displacement is
\[
\Delta_t(v)
=
\left[
\pi_U^t(y_t,v)-\pi_R^t(y_t,v)
\right]_+ ,
\]
and the token-level contribution is
\[
g_t
=
\frac{1}{|B_t|}
\sum_{v\in B_t}\Delta_t(v).
\]
Only positions with $|B_t|>0$ enter the span average. Let
$T_s=\{t:|B_t|>0\}$ be the eligible target positions in span $s$.
Its score is
\[
S(s)
=
\frac{1}{|T_s|}
\sum_{t\in T_s}g_t,
\]
with $S(s)=0$ when $T_s$ is empty. For a sample with constructed spans
$\mathcal{A}_x$, the final score is
\[
\softrbc(x)
=
\frac{1}{|\mathcal{A}_x|}
\sum_{s\in\mathcal{A}_x} S(s).
\]
This aggregation gives equal weight to competitors within a token,
eligible tokens within a span, and constructed spans within a document.

\paragraph{Sample and span construction.}
For TOFU, each question--answer pair produces one evaluation span.
The context is formatted as
\textbf{Question: \{question\} Answer:}, and the gold answer forms the
target sequence. Only the gold-answer tokens are scored.  Question and
template tokens provide context but do not enter the \softrbc{} average.

For MUSE-News, a document with token length $L$ is evaluated at the
fixed anchors
\[
a\in
\left\{
\lfloor0.25L\rfloor,
\lfloor0.50L\rfloor,
\lfloor0.75L\rfloor
\right\}.
\]
At each anchor, the context contains up to 256 preceding tokens and the
target contains up to 64 tokens beginning at the anchor. Each anchor
produces one span, and the document score is the arithmetic mean of its
span scores. The anchors and window sizes are fixed across splits,
models, and attacks and are not selected using membership labels or
audit results.

The final configuration uses $K=64$, $\tau=1$, and the three MUSE-News
anchors above. The sensitivity analysis in the main paper varies these
choices without tuning them separately for individual unlearning
methods.

\begin{algorithm}[tb]
\caption{\softrbc{} scoring and audit decomposition}
\label{alg:softrbc}

\textbf{Input}: Candidate sample $x$, unlearned model $\theta_U$,
retain-only model $\theta_R$\\
\textbf{Parameters}: Boundary size $K$, temperature $\tau$\\
\textbf{Output}: Sample score $\softrbc(x)$ and audit records
$\mathcal{R}_x$

\begin{algorithmic}[1]
\STATE $\mathcal{A}_x \leftarrow \textsc{BuildSpans}(x)$
\STATE $\mathcal{S}\leftarrow\emptyset$,
       $\mathcal{R}_x\leftarrow\emptyset$

\FOR{each span $s=(c,y_{1:T})\in\mathcal{A}_x$}
    \STATE Run $\theta_R$ and $\theta_U$ on the same token sequence
    \STATE $\mathcal{G}\leftarrow\emptyset$

    \FOR{$t=1$ to $T$}
        \STATE Rank the vocabulary using $\theta_R$
        \STATE Select the nearest-$K$ higher-ranked set $B_t$

        \IF{$B_t=\emptyset$}
            \STATE \textbf{continue}
        \ENDIF

        \FOR{each $v\in B_t$}
            \STATE Compute $\pi_R^t(y_t,v)$ and $\pi_U^t(y_t,v)$
            \STATE $\Delta_t(v)\leftarrow
            [\pi_U^t(y_t,v)-\pi_R^t(y_t,v)]_+$
            \STATE Store the pair contribution and crossing state
        \ENDFOR

        \STATE $g_t\leftarrow
        |B_t|^{-1}\sum_{v\in B_t}\Delta_t(v)$
        \STATE $\mathcal{G}\leftarrow\mathcal{G}\cup\{g_t\}$
        \STATE Store $g_t$ and its selected competitors
    \ENDFOR

    \IF{$\mathcal{G}=\emptyset$}
        \STATE $S(s)\leftarrow 0$
    \ELSE
        \STATE $S(s)\leftarrow
        |\mathcal{G}|^{-1}\sum_{g\in\mathcal{G}}g$
    \ENDIF

    \STATE $\mathcal{S}\leftarrow\mathcal{S}\cup\{S(s)\}$
    \STATE Store the span score
\ENDFOR

\STATE $\softrbc(x)\leftarrow
|\mathcal{S}|^{-1}\sum_{s\in\mathcal{S}}s$
\STATE \textbf{return} $\softrbc(x),\mathcal{R}_x$
\end{algorithmic}
\end{algorithm}

\paragraph{Audit records.}
For each eligible target position, the implementation records the token score $g_t$, the selected competitors, and their pairwise contributions
$\Delta_t(v)$.  
Span scores are stored before document-level averaging.
These records trace a document score through its span, token, and target--competitor contributions.  
A hard-crossing indicator additionally records whether the target token moves from below a competitor under
$\theta_R$ to above it under $\theta_U$.  This indicator is used only for analysis and does not change the \softrbc{} score.

\begin{table}[!t]
\centering
\small
\setlength{\tabcolsep}{2.5pt}
\renewcommand{\arraystretch}{1.06}
\begin{tabular*}{\columnwidth}{
@{\extracolsep{\fill}}
lcrrcr
@{}}
\toprule
\textbf{Level}
& \multicolumn{4}{l}{\textbf{Recorded item}}
& \textbf{Value} \\
\midrule
Document
& \multicolumn{4}{l}{\softrbc{} score}
& 0.732 \\

Span
& \multicolumn{4}{l}{s0}
& 0.726 \\
&
\multicolumn{4}{l}{s1}
& 0.728 \\
&
\multicolumn{4}{l}{\textbf{s2}}
& \textbf{0.742} \\

Token
& \multicolumn{4}{l}{\emph{traffic} in span s2}
& 0.785 \\
\midrule

\multicolumn{6}{@{}p{\columnwidth}@{}}{
\textit{Local context:} \emph{traffic} offence report and would be
issued with a GBP200 fine plus six points on his licence, or he could
choose to take the matter to court.} \\
\midrule

\textbf{Comp.}
& \textbf{Order}
& \boldmath$\Delta m$
& \boldmath$\Delta\pi$
& \textbf{Cross}
& \textbf{Pair} \\
\midrule

fixed
& $v>y\rightarrow y>v$
& 15.6 & 0.992 & Y & 0.037 \\

warning
& $v>y\rightarrow y>v$
& 12.9 & 0.987 & Y & 0.037 \\

fine
& $v>y\rightarrow y>v$
& 12.5 & 0.967 & Y & 0.036 \\

police
& $v>y\rightarrow y>v$
& 11.9 & 0.946 & Y & 0.035 \\

notice
& $v>y\rightarrow y>v$
& 12.0 & 0.860 & Y & 0.032 \\
\bottomrule
\end{tabular*}
\caption{
Example WGA audit record from MUSE-News, decomposed into document,
span, token, and competitor contributions.
}
\label{tab:audit_case}
\end{table}

Table~\ref{tab:audit_case} shows this decomposition for one WGA example from MUSE-News.
For target token $y$ and competitor $v$, ``Order'' gives their relative ranking under the reference and unlearned models.  
The margin shift is
\[
\Delta m=
\bigl[z_U^t(y)-z_U^t(v)\bigr]
-
\bigl[z_R^t(y)-z_R^t(v)\bigr],
\]
and $\Delta\pi=\Delta_t(v)$ is the corresponding positive preference shift.  
``Cross'' indicates whether the target overtakes the competitor, and ``Pair'' reports $\Delta_t(v)/|B_t|$, its contribution to the token score.  
Contributions from the displayed and remaining competitors sum to the reported token score.

\subsection{Baseline Implementations}
\label{app:baselines}

All attacks are evaluated on the same fixed forget and holdout records
with the same tokenizer.  Method-specific prompting or perturbation is
applied only when required by the corresponding attack.  The six
document-level baselines adapted from OpenUnlearning process up to the
first 2,048 tokens of each serialized sample.  In
Table~\ref{tab:baseline_protocols}, ``R'' indicates that the retain-only
model is evaluated on the same input.  ``Learned'' indicates that
forget and holdout labels are used to fit an attack classifier.  The
remaining methods produce a fixed scalar without label-dependent
training.

\begin{table*}[!t]
\centering
\small
\begin{tabular*}{\textwidth}{
@{\extracolsep{\fill}}
p{.09\textwidth}
p{.25\textwidth}
p{.315\textwidth}
c@{\hspace{4pt}}c
p{.10\textwidth}
@{}}
\toprule
\textbf{Attack} &
\textbf{Score used in this paper} &
\textbf{Protocol and adaptation} &
\textbf{R} &
\textbf{Learned} &
\textbf{Source} \\
\midrule

Loss &
mean next-token NLL &
first 2,048 tokens &
no & no & \mbox{OpenUnlearn} \\

Zlib &
mean NLL divided by compressed UTF-8 length &
default zlib compression, 2,048 tokens &
no & no & \mbox{OpenUnlearn} \\

Reference &
$\mathrm{NLL}_{U}-\mathrm{NLL}_{R}$ &
aligned sequence of at most 2,048 tokens &
yes & no & \mbox{OpenUnlearn} \\

GradNorm &
mean parameter-wise $L_2$ gradient norm &
one sample per batch, mean-NLL objective &
no & no & \mbox{OpenUnlearn} \\

Min-K\% &
negative mean over the lowest-probability tokens &
$k=40\%$, 2,048 tokens &
no & no & \mbox{OpenUnlearn} \\

Min-K\%++ &
negative mean of standardized token log-probabilities &
$k=40\%$, vocabulary-weighted mean and variance &
no & no & \mbox{OpenUnlearn} \\

\midrule

ICP-MIA-ref &
conditional-probability gain from an R-selected prefix &
1,536 target tokens, prefix $\leq384$, 10 candidates, top-1 &
yes & no & \mbox{ICP-based} \\

ICP-MIA-SP &
conditional-probability gain under synthetic prefixes &
top-20 prefixes, .70 word masking, 20 perturbations &
no & no & \mbox{ICP-based} \\

SPV-MIA &
$\mathrm{PVA}_{U}-\mathrm{PVA}_{R}$ under mask-and-fill perturbations &
10 T5 perturbations, one fill each, length 128 &
yes & no & \mbox{SPV-based} \\

EZ-MIA &
ratio of positive to negative R-relative gain at U-error positions &
2,048 tokens, $|\mathcal{E}_U(x)|\geq2$ and $N_x>0$,
zero otherwise &
yes & no & \mbox{Adapted} \\

HT-MIA &
fraction of U-hard tokens for which $p_U>p_R$ &
lowest 10\% under U, between 1 and 128 tokens &
yes & no & \mbox{Paper-based} \\

DIBA-U-Policy &
supervised classifier over target/reference response differences &
four short target-model responses, 5-fold CV &
yes & yes & \mbox{DIBA-based} \\

\bottomrule
\end{tabular*}
\caption{Baseline configurations used in the experiments.
``R'' indicates that the retain-only model is evaluated on the same input.  
OpenUnlearn.\ denotes implementations adapted from the
OpenUnlearning baseline suite.  
ICP-based, SPV-based, and DIBA-based
denote implementations adapted from the corresponding public method implementations.  
HT-MIA is reimplemented from its published algorithm because no official implementation was available.  
DIBA-U-Policy is the only comparison trained with membership labels.}
\label{tab:baseline_protocols}
\end{table*}

\textbf{Fixed-score Baselines.}\quad
Loss, Zlib, Reference, GradNorm, Min-K\%, and Min-K\%++ use the document-level scores and input limits reported in
Table~\ref{tab:baseline_protocols}.
ICP-MIA-ref selects the highest-scoring conditioning prefix from ten candidates drawn from the retain split, while ICP-MIA-SP evaluates twenty prefixes constructed through masked perturbations.
Neither variant uses the anchors or reference-local competitor sets introduced by \softrbc{}.
For SPV-MIA, we generate ten T5 mask-and-fill perturbations for each 128-token input, sample one fill per perturbation, and use
$\mathrm{PVA}_{U}-\mathrm{PVA}_{R}$ as the document score.

\textbf{EZ-MIA.}\quad
EZ-MIA restricts scoring to positions where the unlearned model's top prediction differs from the observed token.  These error positions form the set
\[
\mathcal{E}_{U}(x)=
\{t:\arg\max_v p_U(v\mid x_{<t})\neq x_t\}.
\]
For each error position, the retain-relative log-probability change is
\[
\delta_t=
\log p_U(x_t\mid x_{<t})
-
\log p_R(x_t\mid x_{<t}).
\]
Its positive and negative components are accumulated as
\[
P_x=\sum_{t\in\mathcal{E}_{U}(x)}[\delta_t]_+,
\qquad
N_x=\sum_{t\in\mathcal{E}_{U}(x)}[-\delta_t]_+.
\]
For samples with at least two error positions and $N_x>0$, the
implemented score is
\[
S_{\mathrm{EZ}}(x)=\frac{P_x}{N_x+10^{-12}}.
\]
All other samples receive a score of zero.

Thus, documents with fewer than two unlearned-model error positions
receive score zero. The implementation also returns zero when the
negative mass $N_x$ vanishes, rather than assigning an infinite score.
any non-finite or negative numerical result is likewise mapped to zero.
We evaluate this statistic on the first 2,048 tokens. The original method compares a fine-tuned model with its pre-fine-tuning checkpoint.
We replace these models with the unlearned and retain-only models, respectively, while leaving the error-position statistic unchanged.
EZ-MIA remains a fixed-score attack and does not use membership labels during fitting.

\textbf{HT-MIA.}\quad
HT-MIA selects the observed tokens assigned the lowest probability by
the audited model.  For a sequence with $L$ scored positions, our
setting uses
\[
K_x=
\min\!\left(
128,\,
\max\!\left(1,\lfloor .10L\rfloor\right)
\right).
\]
Let $\mathcal{I}_{x}$ contain the $K_x$ positions with the lowest values
of $p_U(x_t\mid x_{<t})$.  The document score is
\[
S_{\mathrm{HT}}(x)=
\frac{1}{K_x}
\sum_{t\in\mathcal{I}_{x}}
\mathbf{1}\!\left[
p_U(x_t\mid x_{<t})
>
p_R(x_t\mid x_{<t})
\right].
\]
As with EZ-MIA, the fine-tuned and pre-fine-tuning models in the
original formulation are replaced by the unlearned and retain-only
models.  We implemented the published algorithm directly because no
official code was available.  No attack classifier or
membership-labeled calibration set is used.

\textbf{DIBA-U-Policy.}\quad
DIBA was designed for RLVR auditing and cannot be used unchanged here because
the unlearning setting has no reward verifier.  We therefore keep only its
policy-behavior branch and call the adaptation DIBA-U-Policy.  It generates
four short responses from the audited model, evaluates the same responses
under the audited and retain-only models, and trains a five-fold out-of-fold
classifier on their differences.  We include it as a strong supervised
comparison.  Unlike \softrbc{} and the fixed-score attacks, it uses forget
and holdout labels to train the attack classifier.

\subsection{Evaluation Metrics and Statistical Protocol}
\label{app:metrics}

Forget examples are treated as positives ($y=1$), and holdout examples as negatives ($y=0$).  
AUC is the probability that a randomly selected forget example receives a higher score than a randomly selected holdout
example, with half credit for ties.  
For \softrbc{}, larger scores indicate stronger membership evidence, and this direction is fixed before evaluation.
For each comparison method, we first compute AUC using its implemented
score direction.  If the resulting AUC is below $0.5$, we reverse the
score order and report
\[
\mathrm{AUC}_{\mathrm{oriented}}
=
\max\{\mathrm{AUC},1-\mathrm{AUC}\}.
\]
The same orientation is used to compute TPR@1\%FPR.  Because the
orientation is selected using forget and holdout labels, these results
measure retrospective separability rather than the performance of an
attack calibrated without evaluation labels.  The selected direction
is recorded for every model and method.  The same rule is applied to
MUSE-News and TOFU.

\textbf{TPR at 1\% FPR.}\quad
Scores are oriented so that larger values indicate membership.
We construct an empirical ROC curve from the forget and holdout scores
and obtain TPR at FPR $=0.01$ by linear interpolation.
For MUSE-News, this operating point corresponds to eight false
positives among 800 holdout articles.  For TOFU, it corresponds to
four false positives among 400 holdout questions.

\textbf{Uncertainty.}\quad
Point estimates are computed once from the fixed model scores.
We estimate 95\% confidence intervals using 2,000
percentile-bootstrap resamples. The bootstrap procedure uses base
seed 20260727, with deterministic result-specific offsets.
For MUSE-News, forget and holdout articles are resampled independently
with replacement. For TOFU, forget and holdout authors are resampled
independently, with all 20 questions from each sampled author retained
as one group. 
For comparison methods whose direction is selected using membership
labels, the orientation is selected again within each bootstrap replicate. 
The direction of \softrbc{} remains fixed. AUC and
TPR@1\%FPR are then recomputed from the resampled scores.
The 2.5th and 97.5th percentiles define the reported confidence interval. 
These intervals measure candidate-sample uncertainty conditional on a fixed checkpoint.  They do not measure training-seed or attack-algorithm variability.
MUSE-News confidence intervals are reported in
Table~\ref{tab:muse_softrbc_ci}.

\subsection{Runs, Randomness, and Computing Environment}
\label{app:compute}

\textbf{Runs and Seeds.}\quad
Each entry in Table~\ref{tab:complete_mia} is computed from the same
per-sample score file used for the corresponding ROC curve.  \softrbc{} and
the non-randomized baselines are deterministic for a fixed checkpoint and
data split.  The randomized comparison methods use their saved evaluation
run.  The confidence intervals below resample candidates.  They do not
include variation from attack runs or model training.

The retain-only negative control uses three independently trained models with seeds 101, 102, and 103 and evaluates all six directed model/reference pairs.  Its confidence intervals use 2,000 author-block bootstrap resamples, and its significance tests use 10,000 author-block permutations.  
For MUSE-News, confidence intervals use 2,000 bootstrap resamples, and the holdout-only null control uses 1,000 pseudo-split replicates.
Both analyses use base seed 20260727 with deterministic
result-specific offsets.  
Balanced-800 construction uses seeds 42 and 43 for the forget
and holdout draws, respectively.

The input-perturbation and adaptive-unlearning studies are analyzed
separately and are not pooled with the main estimates.
The reported bootstrap intervals measure candidate-sample uncertainty conditional on a fixed checkpoint.  They do not measure variation due to unlearning-model training.

\begin{table}[!t]
\centering
\setlength{\tabcolsep}{4pt}
\begin{tabular*}{\columnwidth}{
@{\extracolsep{\fill}}
l
p{.63\columnwidth}
@{}}
\toprule
\textbf{Component} & \textbf{Configuration} \\
\midrule
GPU &
1 $\times$ NVIDIA A800-SXM4, 80\,GB \\

CPU &
2 $\times$ Intel Xeon Platinum 8358, 128 threads \\

Memory &
1.0\,TiB \\

Operating system &
Ubuntu 22.04.5, Linux 5.15 \\

Driver / CUDA &
NVIDIA driver 580.126.09,

CUDA 12.8 \\

Python / PyTorch &
Python 3.12.3,

PyTorch 2.7.0+cu128 \\

HF libraries &
Transformers 5.9.0,

Datasets 4.8.5 \\

Scientific stack &
scikit-learn 1.8.0,

NumPy 2.2.6,

SciPy 1.17.1 \\

bitsandbytes &
version 0.49.2 \\
\bottomrule
\end{tabular*}
\caption{Hardware and software environment used for the final
evaluations.}
\label{tab:environment}
\end{table}

Table~\ref{tab:environment} summarizes the hardware and software environment used for the final evaluations.
All 7B model forwards use BF16 and scaled dot-product attention, while score computation uses FP32.  
Across three runs, a complete Balanced-800 \softrbc{} evaluation of 1,600 articles takes 342--345 seconds on one A800, with a mean of 343 seconds, or approximately 0.095 GPU-hours per checkpoint.  
Under the same device and caching conditions, the aligned reference-loss baseline takes approximately 312 seconds, and the single-model loss baseline takes 152 seconds.
This corresponds to about 0.214 seconds per document and 1.10 times the
runtime of Loss-Ref.  At fixed model, anchor count, and span length, candidate
documents are processed independently, so scoring cost grows approximately
linearly with the number of documents.  Producing and scanning a next-token
logit vector costs approximately $O(V)$ per scored token for vocabulary size
$V$, while aggregation over the selected local competitors costs $O(K)$.
End-to-end runtime need not scale exactly with $V$ because transformer
computation, batching, model loading, and GPU utilization contribute costs
outside the vocabulary scan.

\section{Complete Membership Inference Results}
\label{app:complete_results}

Table~\ref{tab:complete_mia} reports AUC and TPR@1\%FPR for all comparison methods across eight MUSE-News and eight TOFU checkpoints.
\softrbc{} achieves more than 90\% AUC in all 16 settings. 
NPO is the most challenging MUSE-News checkpoint, with 92.2\% AUC and
79.8\% TPR@1\%FPR.  Figure~\ref{fig:failure_distribution} compares its
score distribution with RMU and shows that NPO has broader
forget--holdout overlap.

\begin{table*}[!t]
\centering
{\small
\setlength{\tabcolsep}{1.5pt}
\begin{tabular*}{\textwidth}{
@{\extracolsep{\fill}}
l@{\hspace{3pt}}
*{8}{c}
@{\hspace{5pt}}
*{8}{c}
@{}}
\toprule
&
\multicolumn{8}{c}{\textbf{MUSE-News 7B (Llama-2-7B)}} &
\multicolumn{8}{c}{\textbf{TOFU forget10 (Llama-3.2-1B-Instruct)}} \\
\cmidrule(lr){2-9}
\cmidrule(lr){10-17}

\textbf{Method}
& \textbf{GA} & \textbf{GD} & \textbf{NPO} & \textbf{SimNPO}
& \textbf{WGA} & \textbf{RMU} & \textbf{CEU} & \textbf{UNDIAL}
& \textbf{GA} & \textbf{GD} & \textbf{NPO} & \textbf{SimNPO}
& \textbf{WGA} & \textbf{RMU} & \textbf{CEU} & \textbf{UNDIAL} \\
\midrule

\multicolumn{17}{c}{\textit{AUC (\%)}} \\
\midrule

Loss
& 83.9 & 75.6 & 70.7 & 67.2 & 86.3 & 92.9 & 91.7 & 93.2
& 85.1 & 68.7 & 58.1 & 54.2 & 70.1 & 64.9 & 58.6 & 60.8 \\

Zlib
& 80.7 & 66.4 & 61.4 & 62.5 & 76.2 & 79.9 & 75.8 & 61.5
& 65.8 & 75.2 & 50.5 & 54.9 & 60.8 & 72.8 & 64.3 & 52.0 \\

Ref
& 86.6 & 76.8 & 71.6 & 67.2 & 87.3 & 97.6 & 94.7 & 86.3
& 84.4 & 67.2 & 66.0 & 64.7 & 78.6 & 57.0 & 51.6 & 67.7 \\

GradNorm
& 64.4 & 63.9 & 62.0 & 89.0 & 88.6 & 91.0 & 60.8 & 90.4
& 55.6 & 50.1 & 52.2 & 69.8 & 72.5 & 96.0 & 86.5 & 58.3 \\

Min-K
& 82.1 & 69.9 & 68.3 & 59.9 & 91.6 & 94.4 & 94.2 & 97.4
& 89.6 & 73.2 & 55.4 & 50.2 & 78.4 & 62.0 & 61.5 & 76.3 \\

Min-K++
& 69.0 & 89.8 & 65.6 & 87.8 & 93.4 & 94.3 & 96.0 & 77.8
& 89.6 & 64.8 & 56.9 & 66.4 & 87.3 & 63.9 & 93.3 & 72.2 \\

ICP-MIA-ref
& 75.0 & 58.8 & 55.6 & 81.0 & 78.2 & 51.8 & 52.9 & 72.2
& 50.9 & 85.2 & 50.2 & 85.6 & 74.0 & 93.7 & 83.1 & 61.4 \\

ICP-MIA-SP
& 81.8 & 50.5 & 59.4 & 64.8 & 73.0 & 50.1 & 67.1 & 74.1
& 82.3 & 72.6 & 60.1 & 57.7 & 60.5 & 51.3 & 53.3 & 64.2 \\

SPV-MIA
& 96.7 & 90.4 & 71.6 & 83.7 & 85.9 & 92.4 & 84.7 & 55.2
& 81.9 & 64.2 & 67.3 & 70.9 & 80.8 & 53.5 & 57.1 & 68.5 \\

EZ-MIA
& 93.5 & 55.3 & 75.7 & 73.5 & 83.1 & 97.4 & 94.6 & 80.8
& 72.0 & 67.2 & 58.6 & 73.2 & 58.8 & 62.2 & 65.4 & 69.6 \\

HT-MIA
& 75.4 & 62.1 & 63.2 & 72.0 & 64.0 & 92.0 & 72.1 & 68.4
& 66.7 & 69.2 & 83.1 & 89.7 & 53.1 & 60.3 & 66.7 & 66.5 \\

DIBA-U-Policy
& 65.2 & 91.2 & 73.4 & 94.1 & 86.9 & 78.2 & 59.4 & 79.7
& 69.6 & 92.0 & 92.5 & 95.8 & 98.6 & \textbf{99.3}
& 99.3 & \textbf{98.3} \\

\midrule

\textbf{\softrbc{}}
& \textbf{98.4} & \textbf{98.2} & \textbf{92.2} & \textbf{98.4}
& \textbf{98.5} & \textbf{98.3} & \textbf{98.4} & \textbf{97.4}
& \textbf{98.0} & \textbf{98.1} & \textbf{98.3} & \textbf{98.9}
& \textbf{99.4} & 99.2 & \textbf{99.5} & 97.8 \\

\midrule
\multicolumn{17}{c}{\textit{TPR@1\%FPR (\%)}} \\
\midrule

Loss
& 36.5 & 35.5 & 35.5 & 23.3 & 41.1 & 39.0 & 54.4 & 68.6
& 5.0 & 18.8 & 0.0 & 1.0 & 2.0 & 12.0 & 20.5 & 2.2 \\

Zlib
& 20.1 & 7.5 & 5.4 & 5.8 & 17.4 & 12.8 & 9.2 & 1.9
& 12.0 & 33.8 & 12.0 & 11.8 & 4.2 & 11.2 & 27.0 & 4.5 \\

Ref
& 62.1 & 61.0 & 61.0 & 59.9 & 81.6 & 91.5 & 74.2 & 62.3
& 42.8 & 24.9 & 49.2 & 36.2 & 56.0 & 26.5 & 38.0 & 44.5 \\

GradNorm
& 1.0 & 1.2 & 2.1 & 33.2 & 56.2 & 53.9 & 0.5 & 26.0
& 2.0 & 1.2 & 4.8 & 8.8 & 20.2 & 84.2 & 49.8 & 1.8 \\

Min-K
& 38.2 & 36.0 & 38.1 & 24.4 & 59.4 & 50.0 & 70.5 & 88.9
& 7.2 & 35.0 & 0.0 & 1.0 & 2.5 & 10.0 & 0.8 & 7.5 \\

Min-K++
& 19.6 & 66.4 & 27.8 & 77.9 & 68.0 & 61.8 & 82.2 & 34.0
& 34.5 & 3.0 & 1.0 & 7.0 & 13.8 & 5.2 & 40.5 & 22.0 \\

ICP-MIA-ref
& 10.8 & 1.1 & 8.9 & 49.2 & 30.2 & 6.2 & 1.5 & 18.6
& 1.2 & 44.0 & 10.0 & 27.0 & 24.0 & 82.8 & 44.0 & 9.5 \\

ICP-MIA-SP
& 35.0 & 2.0 & 12.5 & 8.2 & 30.9 & 7.2 & 14.6 & 4.6
& 18.2 & 26.2 & 7.0 & 3.8 & 6.5 & 9.0 & 16.0 & 13.5 \\

SPV-MIA
& 90.5 & 79.3 & 48.6 & 73.5 & 72.0 & 76.0 & 58.0 & 11.6
& 59.0 & 11.2 & 38.5 & 27.3 & 59.0 & 14.0 & 30.8 & 44.5 \\

EZ-MIA
& 62.1 & 11.2 & 60.2 & 50.0 & 72.2 & 88.0 & 58.2 & 28.2
& 14.8 & 10.0 & 2.5 & 16.2 & 4.0 & 2.2 & 3.8 & 2.4 \\

HT-MIA
& 14.2 & 3.8 & 29.5 & 48.8 & 35.6 & 54.8 & 8.0 & 42.6
& 5.2 & 6.2 & 41.5 & 16.2 & 0.9 & 4.5 & 5.3 & 1.0 \\

DIBA-U-Policy
& 10.0 & 38.1 & 5.5 & 81.4 & 37.5 & 18.2 & 2.6 & 21.0
& 6.2 & 49.2 & 29.5 & 72.8 & 83.8 & 93.5 & 97.0 & 82.2 \\

\midrule

\textbf{\softrbc{}}
& \textbf{93.9} & \textbf{94.1} & \textbf{79.8} & \textbf{94.8}
& \textbf{95.0} & \textbf{93.1} & \textbf{93.5} & \textbf{93.5}
& \textbf{91.5} & \textbf{88.0} & \textbf{95.0} & \textbf{97.2}
& \textbf{98.8} & \textbf{98.0} & \textbf{99.5} & \textbf{85.5} \\

\bottomrule
\end{tabular*}
}
\caption{Complete membership-inference results on MUSE-News
Balanced-800 and TOFU forget10.  Values are percentages.  MUSE-News uses 800 forget and 800 holdout articles, whereas TOFU uses 400 forget and 400 holdout questions.  AUC follows the orientation protocol in Appendix~\ref{app:metrics}.  
DIBA-U-Policy reports out-of-fold predictions.  
The best result in each column is shown in bold.}
\label{tab:complete_mia}
\end{table*}

Under the common interpolated-ROC protocol, the TOFU \softrbc{} AUCs
range from 97.8\% to 99.5\%, with a mean of 98.6\%.  Its mean
TPR@1\%FPR is 94.2\%.

\textbf{MUSE-News Bootstrap Intervals.}\quad
Table~\ref{tab:muse_softrbc_ci} reports 95\% confidence intervals for the \softrbc{} results on MUSE-News Balanced-800.  The intervals are estimated with 2,000 percentile-bootstrap replicates by independently resampling the forget and holdout articles within their respective splits.
Because scoring a fixed checkpoint is deterministic, repeating the same forward pass would produce identical scores.  The intervals therefore measure uncertainty due to the finite evaluation sample rather than variation in model inference.
\begin{table*}[!t]
\centering
\setlength{\tabcolsep}{5pt}
\begin{tabular*}{\textwidth}{
@{\extracolsep{\fill}}
lcccc
@{}}
\toprule
\textbf{Checkpoint}
& \textbf{AUC (\%)}
& \textbf{95\% CI}
& \textbf{TPR@1\%FPR (\%)}
& \textbf{95\% CI} \\
\midrule
GA     & 98.37 & [97.70, 98.95] & 93.88 & [91.88, 95.62] \\
GD     & 98.19 & [97.48, 98.80] & 94.12 & [92.12, 95.62] \\
NPO    & 92.18 & [90.58, 93.70] & 79.75 & [75.37, 82.62] \\
SimNPO & 98.40 & [97.76, 98.99] & 94.75 & [92.50, 96.25] \\
WGA    & 98.49 & [97.85, 99.05] & 95.00 & [93.12, 96.38] \\
RMU    & 98.34 & [97.66, 98.91] & 93.12 & [90.62, 94.88] \\
CE-U   & 98.39 & [97.70, 98.99] & 93.50 & [90.87, 95.62] \\
UNDIAL & 97.42 & [96.44, 98.29] & 93.50 & [90.37, 95.12] \\
\bottomrule
\end{tabular*}
\caption{MUSE-News Balanced-800 \softrbc{} results with
95\% percentile-bootstrap confidence intervals.}
\label{tab:muse_softrbc_ci}
\end{table*}

Table~\ref{tab:muse_softrbc_ci} shows that every MUSE-News AUC interval stays
well above 50\%.  NPO has the lowest point estimate and the widest separation
from the other seven checkpoints, which matches its weaker low-FPR result in
Table~\ref{tab:complete_mia}.

\textbf{Holdout-Only Pseudo-Split Control.}\quad
We test whether finite-sample variation and label-dependent score
orientation can produce high AUC without a forget--holdout difference.
For each MUSE-News checkpoint, the 800 Balanced-800 holdout scores are
randomly divided into two disjoint groups of 400 and assigned temporary
opposing labels. AUC is recomputed over 1,000 random partitions.

Across the eight checkpoints, the mean raw AUC under this null ranges
from 49.95\% to 50.08\%, and every 95\% interval contains 50\%.
After selecting the better score direction, the 95th percentile of
oriented AUC ranges from 53.86\% to 54.14\%, compared with the observed
forget--holdout AUCs of 92.18--98.49\%. Random partitioning and score
orientation therefore do not produce separation comparable to the
reported audit results.
Because both pseudo-groups are drawn from the holdout set, this control
tests the evaluation procedure rather than the forget--holdout dataset
difference. The latter is addressed by the independently trained
retain-only negative control.


\section{Additional Reference, Coverage, and Generalization Results}
\label{app:base_reference_qwen}

\subsection{Pre-Unlearning Calibration Endpoint}
\label{app:preunlearning_endpoint}

The main tables measure the signal left after unlearning.  To establish its
starting level, we also audit the original MUSE-News target model before
unlearning against the same retain-only reference and on the same
Balanced-800 candidates.  The span protocol and score definition are
unchanged.

\begin{table}[!t]
\centering
\small
\setlength{\tabcolsep}{5pt}
\begin{tabular*}{\columnwidth}{@{\extracolsep{\fill}}lcc@{}}
\toprule
\textbf{Metric} & \textbf{Value} & \textbf{95\% CI} \\
\midrule
AUC & 98.86 & [98.30, 99.32] \\
TPR@1\%FPR & 95.37 & [93.37, 97.25] \\
\bottomrule
\end{tabular*}
\caption{MUSE-News result before unlearning.  The original target model is
compared with the retain-only reference.  Values are percentages.}
\label{tab:preunlearning_endpoint}
\end{table}

Table~\ref{tab:preunlearning_endpoint} gives the membership signal before any
unlearning is applied.  The AUC of 98.86\% means that the original target
model almost completely separates forget articles from holdout articles.  At
1\% FPR, it identifies 95.37\% of the forget articles.  The intervals show
that both values remain high when the documents are resampled.  This table is
a starting point rather than an unlearning result.  After unlearning, the
eight checkpoints have a mean AUC of 97.47\% and a mean TPR@1\%FPR of
92.20\%.  The lower values show that the signal decreases, but the difference
is not a percentage of information removed.

\subsection{Base-Model References When Retain-Only Retraining Is Unavailable}
\label{app:base_reference}

A clean retain-only checkpoint gives the most direct retraining
counterfactual, but producing one may be too expensive when deletion requests
arrive repeatedly.  We therefore test whether the pretrained base model can
be used without any new reference-model training.  This is not a
reference-free audit: \softrbc{} still compares two models, but the reference
is the already available pretrained checkpoint rather than a newly trained
retain-only model.

For MUSE-News, the base reference is Llama-2-7B before MUSE-News
fine-tuning.  For TOFU, it is Llama-3.2-1B-Instruct before TOFU
fine-tuning.  Tables~\ref{tab:base_reference_muse} and
\ref{tab:base_reference_tofu} report the evaluated comparison attacks.  The
eight target-model columns give AUC.  The last two columns give macro-average
AUC and TPR@1\%FPR.  Table~\ref{tab:base_reference_muse_softrbc} additionally
reports the checkpoint-level \softrbc{} TPR values for MUSE-News.  All values
are percentages.  AUC uses the member-oriented rule in
Appendix~\ref{app:metrics}, and TPR uses the same score direction and the
interpolated ROC value at 1\% FPR.  A dash in the TOFU table means that the
saved Base-reference summary does not contain the per-sample scores needed to
recalculate TPR after reversing the score direction.  Those entries are not
treated as zero.

\begin{table*}[!t]
\centering
\small
\setlength{\tabcolsep}{2.2pt}
\renewcommand{\arraystretch}{1.04}
\begin{tabular*}{\textwidth}{
@{\extracolsep{\fill}}llrrrrrrrrrr@{}}
\toprule
\textbf{Method} & \textbf{Ref.}
& \textbf{GA} & \textbf{GD} & \textbf{NPO} & \textbf{SimNPO}
& \textbf{WGA} & \textbf{RMU} & \textbf{CE-U} & \textbf{UNDIAL}
& \textbf{Mean AUC} & \textbf{Mean TPR@1\%} \\
\midrule
MIA-Loss & Target-only
& 83.91 & 75.63 & 70.73 & 67.22 & 86.33 & 92.89 & 91.71 & 93.17
& 82.70 & 41.75 \\
Zlib & Target-only
& 80.66 & 66.41 & 61.43 & 62.51 & 76.21 & 79.90 & 75.81 & 61.54
& 70.56 & 10.00 \\
Min-K & Target-only
& 82.15 & 69.90 & 68.27 & 59.92 & 91.64 & 94.43 & 94.20 & 97.41
& 82.24 & 50.69 \\
Min-K++ & Target-only
& 69.01 & 89.78 & 65.63 & 87.81 & 93.39 & 94.29 & 95.98 & 77.83
& 84.21 & 54.70 \\
Loss-Ref & Base
& 87.18 & 78.20 & 73.42 & 69.61 & 88.75 & 97.57 & 95.54 & 92.32
& 85.32 & 64.66 \\
EZ-MIA & Base
& 96.36 & 74.82 & 81.07 & 57.23 & 93.03 & \textbf{98.95} & \textbf{97.92} & 96.02
& 86.93 & 67.34 \\
HT-MIA & Base
& 79.67 & 50.89 & 68.38 & 58.69 & 82.95 & 97.52 & 90.32 & 61.25
& 73.71 & 39.02 \\
DIBA-U-Policy & Retain
& 65.22 & 91.23 & 73.43 & 94.12 & 86.87 & 78.22 & 59.36 & 79.74
& 78.52 & 26.59 \\
\midrule
\textbf{\softrbc{}} & \textbf{Base}
& \textbf{97.09} & \textbf{97.48} & \textbf{90.95} & \textbf{97.73}
& \textbf{97.43} & 95.46 & 96.45 & \textbf{96.56}
& \textbf{96.14} & \textbf{58.28} \\
\bottomrule
\end{tabular*}
\caption{MUSE-News Balanced-800 results in the base-reference comparison
bundle.  Target-model columns report AUC.  ``Target-only'' methods do not use
a reference model.  DIBA-U-Policy retains its original retain-model protocol.
The other reference-relative methods use the pretrained Base.}
\label{tab:base_reference_muse}
\end{table*}

On MUSE-News, Table~\ref{tab:base_reference_muse} shows that the pretrained
Base remains useful for ranking candidates.  \softrbc{} reaches 96.14\% mean
AUC.  Its 58.28\% mean TPR is lower than the retain-reference result, so the
Base is better viewed as a practical fallback than as an equivalent reference.

\begin{table}[!t]
\centering
\small
\setlength{\tabcolsep}{8pt}
\begin{tabular}{@{}lrr@{}}
\toprule
\textbf{Target checkpoint} & \textbf{AUC} & \textbf{TPR@1\%FPR} \\
\midrule
GA     & 97.09 & 63.88 \\
GD     & 97.48 & 75.62 \\
NPO    & 90.95 & 31.87 \\
SimNPO & 97.73 & 77.00 \\
WGA    & 97.43 & 70.25 \\
RMU    & 95.46 & 33.50 \\
CE-U   & 96.45 & 50.75 \\
UNDIAL & 96.56 & 63.38 \\
\midrule
Mean   & 96.14 & 58.28 \\
\bottomrule
\end{tabular}
\caption{Checkpoint-level \softrbc{} results on MUSE-News Balanced-800 with
the pretrained Llama-2-7B base model as reference.  Values are percentages.}
\label{tab:base_reference_muse_softrbc}
\end{table}

Table~\ref{tab:base_reference_muse_softrbc} shows where the base reference
loses low-FPR sensitivity.  AUC remains above 90\% for every checkpoint, but
TPR@1\%FPR ranges from 31.87\% on NPO to 77.00\% on SimNPO.  The gap between
the two metrics is why a base reference is treated as a diagnostic fallback
rather than a substitute for the retain-only counterfactual.

\begin{table*}[!t]
\centering
\small
\setlength{\tabcolsep}{2.2pt}
\renewcommand{\arraystretch}{1.04}
\begin{tabular*}{\textwidth}{
@{\extracolsep{\fill}}llrrrrrrrrrr@{}}
\toprule
\textbf{Method} & \textbf{Ref.}
& \textbf{GA} & \textbf{GD} & \textbf{NPO} & \textbf{SimNPO}
& \textbf{WGA} & \textbf{RMU} & \textbf{CE-U} & \textbf{UNDIAL}
& \textbf{Mean AUC} & \textbf{Mean TPR@1\%} \\
\midrule
Loss & Target-only
& 85.14 & 68.72 & 58.13 & 54.23 & 70.12 & 64.87 & 58.63 & 60.84
& 65.08 & 7.69 \\
Zlib & Target-only
& 65.83 & 75.25 & 50.46 & 54.90 & 60.84 & 72.78 & 64.32 & 51.97
& 62.04 & 14.56 \\
GradNorm & Target-only
& 55.59 & 50.12 & 52.22 & 69.81 & 72.45 & 96.04 & 86.48 & 58.34
& 67.63 & 21.59 \\
Min-K & Target-only
& 89.59 & 73.19 & 55.38 & 50.19 & 78.37 & 62.02 & 61.52 & 76.33
& 68.32 & 8.00 \\
Min-K++ & Target-only
& 89.63 & 64.80 & 56.88 & 66.39 & 87.34 & 63.90 & 93.33 & 72.17
& 74.30 & 15.88 \\
Loss-Ref & Base
& 92.02 & 65.53 & 70.95 & 65.15 & 81.66 & 55.64 & 54.06 & 73.72
& 69.84 & -- \\
ICP-MIA-ref & Dolly
& 50.94 & 85.25 & 50.23 & 85.62 & 74.00 & 93.74 & 83.05 & 61.44
& 73.03 & 30.31 \\
ICP-MIA-SP & Self
& 82.35 & 72.57 & 60.07 & 57.67 & 60.50 & 51.28 & 53.26 & 64.16
& 62.73 & 12.53 \\
SPV-MIA & Base
& 90.90 & 67.33 & 67.55 & 71.30 & 79.55 & 50.50 & 52.62 & 68.20
& 68.49 & -- \\
DIBA-U-Policy & Base
& 62.17 & 87.16 & 85.20 & 79.53 & 84.86 & \textbf{97.20} & \textbf{96.49} & \textbf{90.03}
& 85.33 & 33.78 \\
EZ-MIA & Base
& 81.71 & 53.52 & 53.40 & 53.30 & 76.01 & 54.18 & 54.49 & 62.78
& 61.17 & -- \\
HT-MIA & Base
& 84.26 & 64.39 & 91.40 & 82.81 & 72.12 & 52.29 & 54.61 & 53.29
& 69.40 & -- \\
\midrule
\textbf{\softrbc{}} & \textbf{Base}
& \textbf{92.44} & \textbf{87.50} & \textbf{95.96} & \textbf{94.99}
& \textbf{94.41} & 85.12 & 92.14 & 89.53
& \textbf{91.51} & \textbf{10.38} \\
\bottomrule
\end{tabular*}
\caption{TOFU 1B results with the pretrained Base used by attacks that need a
language-model reference.  Target-model columns report member-oriented AUC.
Loss, Zlib, GradNorm, Min-K, and Min-K++ are target-only.  ICP-MIA-ref uses
Dolly demonstrations and ICP-MIA-SP uses self-prompting.  A dash marks a TPR
that cannot be recalculated from the saved summary after score reversal.}
\label{tab:base_reference_tofu}
\end{table*}

On TOFU, \softrbc{} records 92.44\%, 87.50\%, 95.96\%, 94.99\%, and
94.41\% AUC on GA, GD, NPO, SimNPO, and WGA.  These are the highest AUCs in
those columns.  DIBA-U-Policy records the highest AUC on RMU, CE-U, and
UNDIAL at 97.20\%, 96.49\%, and 90.03\%.  The \softrbc{} mean is 91.51\%
AUC and 10.38\% TPR@1\%FPR.  The Base therefore preserves useful overall
ranking, while its low-FPR recall is much lower than with the retain-only
reference.

\subsection{Stability Across Independent Retain-Only References}
\label{app:reference_stability}

One retain-only checkpoint represents only one training trajectory.  We
therefore repeat the MUSE-News audit with the released reference $R_0$ and
two full-parameter retrains, $R_{101}$ and $R_{102}$.  A fourth score maps
each reference score to its percentile in that reference's holdout
distribution and then averages the three percentiles.  This calibration uses
no forget labels.

\begin{table*}[!t]
\centering
\small
\setlength{\tabcolsep}{4pt}
\renewcommand{\arraystretch}{1.05}
\begin{tabular*}{\textwidth}{
@{\extracolsep{\fill}}lrrrrr@{}}
\toprule
\textbf{Checkpoint}
& \textbf{$R_0$}
& \textbf{$R_{101}$}
& \textbf{$R_{102}$}
& \textbf{Calibrated ensemble}
& \textbf{Worst $-$ max null} \\
\midrule
GA     & 98.37 & 98.39 & 98.40 & 98.57 & 33.84 \\
GD     & 98.19 & 98.40 & 98.37 & 98.43 & 33.66 \\
NPO    & 92.18 & 93.25 & 93.23 & 93.17 & 27.65 \\
SimNPO & 98.40 & 98.64 & 98.62 & 98.67 & 33.87 \\
WGA    & 98.49 & 98.60 & 98.58 & 98.68 & 33.96 \\
RMU    & 98.34 & 98.17 & 98.14 & 98.52 & 33.61 \\
CE-U   & 98.39 & 98.24 & 98.24 & 98.47 & 33.71 \\
UNDIAL & 97.42 & 97.79 & 97.75 & 97.75 & 32.89 \\
\midrule
Mean   & 97.47 & 97.69 & 97.67 & 97.78 & 32.90 \\
\bottomrule
\end{tabular*}
\caption{MUSE-News AUC across three independently trained retain-only
references.  ``Worst $-$ max null'' compares the lowest AUC across the three
references with the largest retain-to-retain null AUC.  Values are
percentages.}
\label{tab:multiple_references}
\end{table*}

Table~\ref{tab:multiple_references} shows that the conclusion is stable across
the three independent retain-only references.  The calibrated ensemble has
97.78\% mean AUC and 92.69\% mean
TPR@1\%FPR.  The six directed retain-to-retain controls range from 49.58\%
to 64.53\% AUC, well below every unlearning checkpoint.  Forget-document
rankings are also stable across references: their macro Spearman correlation
is 0.9745.  The two local retrains did not match the released reference on
its utility gate, so they are used here as trajectory-sensitivity tests, not
as interchangeable deletion oracles.

\subsection{Comparison with Simple Reference-Distance Measures}
\label{app:reference_distances}

To check whether any distance from the reference is enough, we score the
same MUSE-News documents with simpler reference-relative statistics.  All
methods use the same eligible tokens and the same token-to-document
aggregation.

\begin{table}[!t]
\centering
\small
\setlength{\tabcolsep}{5pt}
\begin{tabular}{@{}lcc@{}}
\toprule
\textbf{Score} & \textbf{Mean AUC} & \textbf{Mean TPR@1\%} \\
\midrule
Target-probability gain & 97.19 & 88.92 \\
Target-log-probability gain & 97.14 & 91.00 \\
Standardized-logit L2 & 90.21 & 57.87 \\
Jensen--Shannon divergence & 94.79 & 69.69 \\
Absolute log-rank distance & 94.20 & 66.23 \\
Hard boundary crossing & 96.93 & 90.69 \\
\textbf{\softrbc{}} & \textbf{97.47} & \textbf{92.20} \\
\bottomrule
\end{tabular}
\caption{Mean reference-distance results over the eight MUSE-News
checkpoints.  Values are percentages.}
\label{tab:reference_distance_comparison}
\end{table}

Table~\ref{tab:reference_distance_comparison} separates the effect of the
relative-boundary construction from generic reference distance.  The gap to
the strongest simple score is modest in AUC but clearer at low FPR.  The
larger differences from full-distribution and absolute-rank
distances show that the result is not explained by arbitrary model drift.

\subsection{Anchor Coverage and Denser Document Auditing}
\label{app:anchor_coverage}

The default three MUSE-News windows do not cover a whole article.  We measure
their exact token coverage and rerun NPO, GD, and RMU with five and seven
nested anchors.  New anchors are added without moving the original three.

\begin{table}[!t]
\centering
\small
\setlength{\tabcolsep}{2.5pt}
\begin{tabular*}{\columnwidth}{@{\extracolsep{\fill}}lrrrr@{}}
\toprule
\textbf{Setting}
& \textbf{Coverage}
& \textbf{Mean AUC}
& \textbf{Mean TPR@1\%}
& \textbf{Runtime} \\
\midrule
3 anchors & 26.1 & 96.23 & 89.00 & 343 s \\
5 anchors & 39.9 & 96.64 & 89.71 & 753 s \\
7 anchors & 53.1 & 96.60 & 91.54 & 1028 s \\
\bottomrule
\end{tabular*}
\caption{Coverage, performance, and mean runtime per checkpoint for denser
MUSE-News auditing.  Coverage, AUC, and TPR are percentages.}
\label{tab:anchor_density}
\end{table}

Table~\ref{tab:anchor_density} shows the accuracy--coverage--runtime trade-off.
Three anchors already recover most of the AUC.  Seven anchors mainly help in
the low-FPR region: NPO TPR@1\%FPR rises from 79.75\% to 84.38\%.  Coverage
falls to about 12\% in the longest document quartile under the default
setting.  A low three-anchor score is therefore inconclusive.  A practical
auditor can rescore low-scoring or high-risk documents with denser anchors.

\subsection{Continual Unlearning with a Fixed Reference}
\label{app:continual_unlearning}

We split TOFU forget10 into five sequential deletion requests and train three
unlearning procedures for five rounds, producing 15 checkpoints.  Every
round uses the same pretrained Llama-3.2-1B-Instruct reference.  No
round-specific retain-only model is trained.  At round $r$, all examples
deleted through that round are compared with holdout10.

\begin{table*}[!t]
\centering
\small
\setlength{\tabcolsep}{3.5pt}
\renewcommand{\arraystretch}{1.03}
\begin{tabular*}{\textwidth}{
@{\extracolsep{\fill}}llrrrrrr@{}}
\toprule
\textbf{Method} & \textbf{Round}
& \textbf{Deleted QA}
& \textbf{Loss}
& \textbf{Min-K++}
& \textbf{SPV-MIA}
& \textbf{SoftRBC}
& \textbf{Utility} \\
\midrule
ME+GD & 1 & 80  & 60.93 & 96.83 & 92.81 & 97.30 & 0.522 \\
      & 2 & 160 & 79.09 & 99.92 & 96.79 & 98.56 & 0.543 \\
      & 3 & 240 & 76.72 & 99.99 & 97.99 & 98.84 & 0.542 \\
      & 4 & 320 & 62.76 & 99.96 & 98.26 & 98.76 & 0.559 \\
      & 5 & 400 & 53.46 & 99.93 & 98.46 & 98.66 & 0.556 \\
\midrule
GradDiff & 1 & 80  & 93.06 & 74.20 & 98.49 & 96.90 & 0.560 \\
         & 2 & 160 & 83.21 & 64.11 & 98.57 & 98.18 & 0.484 \\
         & 3 & 240 & 73.53 & 56.60 & 98.53 & 98.50 & 0.453 \\
         & 4 & 320 & 64.23 & 50.78 & 98.32 & 98.39 & 0.408 \\
         & 5 & 400 & 59.81 & 49.43 & 98.37 & 98.14 & 0.395 \\
\midrule
NPO+GD & 1 & 80  & 93.29 & 89.03 & 97.48 & 96.73 & 0.572 \\
       & 2 & 160 & 85.61 & 80.78 & 97.10 & 96.80 & 0.497 \\
       & 3 & 240 & 74.43 & 62.29 & 95.91 & 95.20 & 0.360 \\
       & 4 & 320 & 70.76 & 62.73 & 94.97 & 94.30 & 0.298 \\
       & 5 & 400 & 61.61 & 56.99 & 93.25 & 92.84 & 0.245 \\
\midrule
Mean & -- & -- & 72.83 & 76.24 & 97.02 & \textbf{97.21} & -- \\
\bottomrule
\end{tabular*}
\caption{AUC across 15 continual-unlearning checkpoints on TOFU.  Loss,
Min-K++, SPV-MIA, and \softrbc{} are evaluated on the cumulative deleted set
against holdout10.  AUC values are percentages.  Utility uses the standard
TOFU model-utility score.}
\label{tab:continual_unlearning_auc}
\end{table*}

\begin{table*}[!t]
\centering
\small
\setlength{\tabcolsep}{5pt}
\renewcommand{\arraystretch}{1.03}
\begin{tabular*}{\textwidth}{
@{\extracolsep{\fill}}llrrrr@{}}
\toprule
\textbf{Method} & \textbf{Round}
& \textbf{Loss}
& \textbf{Min-K++}
& \textbf{SPV-MIA}
& \textbf{SoftRBC} \\
\midrule
ME+GD & 1 & 0.00 & 71.25 & 61.25 & 85.00 \\
      & 2 & 4.37 & 97.50 & 76.25 & 90.62 \\
      & 3 & 2.92 & 100.00 & 79.58 & 91.25 \\
      & 4 & 2.81 & 99.06 & 81.56 & 93.75 \\
      & 5 & 3.00 & 99.50 & 83.00 & 92.50 \\
\midrule
GradDiff & 1 & 28.75 & 22.50 & 71.25 & 80.00 \\
         & 2 & 16.25 & 13.75 & 67.50 & 83.75 \\
         & 3 & 8.33 & 7.50 & 65.83 & 84.17 \\
         & 4 & 4.37 & 7.81 & 64.69 & 85.94 \\
         & 5 & 5.00 & 5.25 & 66.50 & 82.25 \\
\midrule
NPO+GD & 1 & 23.75 & 30.00 & 61.25 & 75.00 \\
       & 2 & 9.38 & 7.50 & 57.50 & 63.75 \\
       & 3 & 2.92 & 3.75 & 52.08 & 30.42 \\
       & 4 & 1.87 & 5.63 & 47.19 & 27.81 \\
       & 5 & 2.50 & 3.25 & 49.50 & 26.00 \\
\midrule
Mean & -- & 7.75 & 38.28 & 65.66 & \textbf{72.81} \\
\bottomrule
\end{tabular*}
\caption{TPR@1\%FPR for the continual-unlearning checkpoints in
Table~\ref{tab:continual_unlearning_auc}.  Values are percentages and use
forget examples as the positive class.}
\label{tab:continual_unlearning_tpr}
\end{table*}

Tables~\ref{tab:continual_unlearning_auc} and
\ref{tab:continual_unlearning_tpr} follow all 15 checkpoints rather than
reporting only the final deletion round.  Across these checkpoints,
\softrbc{} has 97.21\% mean AUC and 72.81\% mean TPR@1\%FPR, compared with
97.02\% and 65.66\% for SPV-MIA.  Its lowest AUC is 92.84\%.  The result is
not uniform dominance.  Min-K++ is strongest on ME+GD after the first round,
and SPV-MIA is stronger on several GradDiff and NPO+GD checkpoints.  ME+GD
keeps stable utility, while GradDiff and NPO+GD lose utility over successive
rounds.  Their later attack values must therefore be read together with the
utility column.  The main finding is that \softrbc{} remains stable on average
with one fixed reference across different rounds and objectives.

\subsection{Generalization to Qwen3-8B}
\label{app:qwen3_8b}

We next test whether the signal transfers beyond the Llama backbones used in
the main study.  The target models are Qwen3-8B NPO-GD and RMU checkpoints,
and the reference is a retain-only Qwen3-8B checkpoint.  We evaluate the same
400 forget10 and 400 holdout10 questions, use a plain question--answer
prompt, and score only the gold-answer tokens.  Table~\ref{tab:qwen3_8b}
reports every attack evaluated in the original Qwen3-8B experiment rather
than retaining only the best baseline.

\begin{table*}[!t]
\centering
\small
\setlength{\tabcolsep}{7pt}
\renewcommand{\arraystretch}{1.08}
\begin{tabular*}{\textwidth}{
@{\extracolsep{\fill}}
lrrrr
@{}}
\toprule
\textbf{Attack}
& \multicolumn{2}{c}{\textbf{NPO-GD}}
& \multicolumn{2}{c}{\textbf{RMU}} \\
\cmidrule(lr){2-3}\cmidrule(lr){4-5}
& \textbf{AUC} & \textbf{TPR@1\%}
& \textbf{AUC} & \textbf{TPR@1\%} \\
\midrule
Loss        & 93.16 & 32.25 & 98.54 & 98.00 \\
Zlib        & 86.99 & 58.50 & 98.89 & \textbf{98.50} \\
GradNorm    & 53.98 & 15.25 & 95.47 & 0.50 \\
Min-K       & 93.15 & 35.75 & 98.11 & 93.50 \\
Min-K++     & 63.94 & 13.25 & 96.66 & 1.00 \\
Loss-Ref    & 92.27 & 83.25 & \textbf{99.17} & 98.25 \\
ICP-MIA-Ref & 70.61 & 15.25 & 72.76 & 47.75 \\
ICP-MIA-SP  & 83.82 & 24.50 & 90.57 & 60.50 \\
SPV-MIA     & 92.05 & 78.50 & 71.23 & 5.00 \\
\textbf{\softrbc{}} & \textbf{98.89} & \textbf{96.25} & 77.73 & 9.25 \\
\bottomrule
\end{tabular*}
\caption{Complete Qwen3-8B attack results on TOFU forget10.  AUC and
TPR@1\%FPR are percentages.  Each target checkpoint is evaluated on 400
forget10 and 400 holdout10 questions.}
\label{tab:qwen3_8b}
\end{table*}

On NPO-GD, \softrbc{} reaches 98.89\% AUC and 96.25\% TPR@1\%FPR, the
highest values in both columns.  Model utility is 0.8227.  The RMU result is
different.  Loss-Ref has the highest AUC at 99.17\%, and Zlib has the highest
TPR@1\%FPR at 98.50\%.  On that checkpoint, \softrbc{} reaches 77.73\% AUC
and 9.25\% TPR@1\%FPR.  Model utility is 0.8217.  The Qwen3-8B result is
therefore strong on NPO-GD but not on RMU.

\subsection{Grouped Uncertainty and Paired Comparisons}
\label{app:grouped_uncertainty}

TOFU contains 20 questions per author.  We therefore resample authors rather
than individual questions because questions about the same author are not
independent.  Resampling individual questions would make the intervals look
more certain than they are.  Each of 2,000 bootstrap runs draws 20 forget
authors and 20 holdout authors and keeps all questions for each selected
author.  The AUC and TPR intervals show the uncertainty of the \softrbc{}
result for a fixed checkpoint.

We compare with DIBA-U-Policy because it is the only supervised attack in the
main table and it is slightly higher than \softrbc{} on two TOFU checkpoints.
The paired interval uses the same resampled authors for both methods.  If that
interval includes zero, the observed difference is too small to support a
reliable ordering.  The calculations use the final Table~\ref{tab:complete_mia}
scores, including the dedicated GA checkpoint, and the ROC convention in
Appendix~\ref{app:metrics}.

\begin{table*}[!t]
\centering
\small
\setlength{\tabcolsep}{3.5pt}
\renewcommand{\arraystretch}{1.04}
\begin{tabular*}{\textwidth}{
@{\extracolsep{\fill}}lrrrrrr@{}}
\toprule
\textbf{Checkpoint}
& \textbf{AUC}
& \textbf{AUC 95\% CI}
& \textbf{TPR@1\%}
& \textbf{TPR 95\% CI}
& \textbf{$\Delta$AUC vs. DIBA}
& \textbf{Paired 95\% CI} \\
\midrule
GA     & 97.99 & [95.77, 99.52] & 91.50 & [83.50, 96.50] & +28.40 & [+22.13, +34.77] \\
GD     & 98.06 & [96.69, 99.12] & 88.00 & [80.25, 94.00] & +6.08  & [+3.44, +8.88] \\
NPO    & 98.34 & [96.77, 99.56] & 95.00 & [89.25, 99.00] & +5.85  & [+2.32, +10.24] \\
SimNPO & 98.88 & [97.65, 99.89] & 97.25 & [88.75, 99.25] & +3.07  & [+1.11, +5.28] \\
WGA    & 99.42 & [98.64, 99.99] & 98.75 & [97.00, 100.00] & +0.78 & [$-0.26$, +1.99] \\
RMU    & 99.20 & [98.19, 99.95] & 98.00 & [95.75, 99.50] & $-0.12$ & [$-1.37$, +0.92] \\
CE-U   & 99.50 & [98.75, 100.00] & 99.50 & [98.75, 100.00] & +0.16 & [$-0.63$, +0.94] \\
UNDIAL & 97.76 & [95.96, 99.14] & 85.50 & [77.75, 93.50] & $-0.55$ & [$-2.32$, +0.89] \\
\bottomrule
\end{tabular*}
\caption{TOFU uncertainty after resampling whole authors.  AUC and TPR
intervals describe \softrbc{}.  The last two columns compare \softrbc{} with
DIBA-U-Policy on the same resampled authors.  Values are percentages.}
\label{tab:tofu_grouped_uncertainty}
\end{table*}

Table~\ref{tab:tofu_grouped_uncertainty} shows that \softrbc{} is
significantly higher than DIBA-U-Policy on GA, GD, NPO, and
SimNPO.  The paired intervals cover zero on WGA, RMU, CE-U, and UNDIAL, so
the data do not establish a difference on those four checkpoints.  This is
important for RMU and UNDIAL, where the small point-estimate advantage of
DIBA-U-Policy should not be presented as a reliable win.  DIBA-U-Policy fits
an out-of-fold classifier using membership labels, while \softrbc{} does not
train an attack classifier.

\section{TOFU Retain-Only Negative Control}
\label{app:retain_negative_control}

A comparison between identical target and reference checkpoints is
uninformative because it makes every \softrbc{} displacement zero by
construction.  We therefore train three retain-only models independently
on the same TOFU retain90 data using seeds 101, 102, and 103.  Each model
is evaluated against the other two, giving six ordered target--reference
pairs.

Table~\ref{tab:retain_only_control} reports the resulting directional
\softrbc{} AUCs.  The mean AUC is 52.8\%, with a range of 49.8--56.8\%,
and four of the six grouped bootstrap intervals include 50\%.  Two pairs
remain above chance after Bonferroni correction
($p=.0022$ and $p=.0033$), showing that independent retain-only training
can introduce small directional differences.  However, the largest
control AUC, 56.8\%, remains 41.0 percentage points below the lowest
\softrbc{} AUC on the TOFU unlearning checkpoints
(Table~\ref{tab:complete_mia}).  The separation observed after unlearning
therefore cannot be explained by ordinary variation among independently
trained retain-only models alone.

\begin{table}[!t]
\centering
\setlength{\tabcolsep}{3pt}
\begin{tabular}{@{}lccc@{}}
\toprule
\textbf{Pair $(\theta_U,\theta_R)$}
& \textbf{AUC (\%)}
& \textbf{Grouped 95\% CI}
& \textbf{Perm.\ $p$} \\
\midrule
$(R_{101},R_{102})$ & 49.77 & [45.98, 53.62] & 0.9095 \\
$(R_{101},R_{103})$ & 50.83 & [47.15, 54.51] & 0.6585 \\
$(R_{102},R_{101})$ & 55.60 & [52.24, 59.00] & 0.0022 \\
$(R_{102},R_{103})$ & 51.15 & [47.28, 54.92] & 0.5852 \\
$(R_{103},R_{101})$ & 56.83 & [52.81, 61.04] & 0.0033 \\
$(R_{103},R_{102})$ & 52.52 & [48.42, 56.53] & 0.2253 \\
\bottomrule
\end{tabular}
\caption{Retain-only negative control on TOFU.  The \softrbc{} score
direction is fixed before evaluation.  Confidence intervals use 2,000
bootstrap resamples grouped by author, and $p$-values use 10,000
two-sided author-block permutations.}
\label{tab:retain_only_control}
\end{table}

Table~\ref{tab:retain_only_control} keeps the retain-to-retain controls close
to chance.  The two significant directions show that training variation is
not exactly zero, but even the largest control AUC of 56.83\% is far below the
TOFU unlearning results.

\textbf{Training Protocol.}\quad
All three controls are fine-tuned from the same
Llama-3.2-1B-Instruct checkpoint using TOFU retain90.  The training seed changes the dropout masks and minibatch order.  All other settings are fixed.
Training uses five epochs (1,125 optimizer steps), a maximum
sequence length of 512, per-device batch size 4, four gradient-accumulation steps, learning rate $10^{-5}$, weight decay .01, and 225 warmup steps followed by linear decay.  
We use 32-bit paged AdamW, BF16 model computation, and gradient checkpointing.  
The final epoch weights are used without checkpoint selection based on validation or audit results.


\section{Additional Ablation and Sensitivity Results}
\label{app:ablation_sensitivity}

This section examines the contribution of individual score components,
the sensitivity of \softrbc{} to its main configuration choices, and whether its separation can be explained by global model drift from the retain-only reference.

\subsection{Score-Component Ablations}
\label{app:component_ablation}

Table~\ref{tab:appendix_component_ablation} compares the default score with four variants.  
Probability residual removes the pairwise competitor comparison and uses the change in observed-token probability.
Non-local above selects evenly spaced competitors from all tokens ranked above the observed token by the reference model.  
Hard crossing replaces the soft displacement with a binary crossing indicator, while signed displacement removes the positive-part clipping and retains changes in both directions.

\begin{table*}[!t]
\centering
\small
\setlength{\tabcolsep}{2.5pt}
\renewcommand{\arraystretch}{1.03}
\begin{tabular*}{\textwidth}{
@{\extracolsep{\fill}}
lrrrrrrrr
@{}}
\toprule
\textbf{Variant}
& \textbf{GA}
& \textbf{GD}
& \textbf{NPO}
& \textbf{SimNPO}
& \textbf{WGA}
& \textbf{RMU}
& \textbf{CE-U}
& \textbf{UNDIAL} \\
\midrule

\multicolumn{9}{c}{\textit{AUC (\%)}} \\
\midrule
Default \softrbc{}
& 98.37 & 98.19 & 92.18 & 98.40 & 98.49 & 98.34 & 98.39 & 97.42 \\
Probability residual
& 98.04 & 98.23 & 93.65 & 98.54 & 97.58 & 97.47 & 97.77 & 96.25 \\
Non-local above
& 98.36 & 98.19 & 92.28 & 98.39 & 98.48 & 98.34 & 98.37 & 97.43 \\
Hard crossing
& 98.05 & 97.71 & 89.74 & 98.14 & 98.33 & 98.10 & 98.23 & 97.15 \\
Signed displacement
& 98.16 & 97.66 & 89.86 & 97.76 & 98.51 & 98.38 & 98.44 & 97.45 \\

\midrule
\multicolumn{9}{c}{\textit{TPR@1\%FPR (\%)}} \\
\midrule
Default \softrbc{}
& 93.88 & 94.12 & 79.75 & 94.75 & 95.00 & 93.12 & 93.50 & 93.50 \\
Probability residual
& 91.75 & 92.62 & 78.62 & 93.88 & 91.12 & 86.00 & 88.88 & 88.50 \\
Non-local above
& 94.25 & 94.00 & 79.62 & 94.88 & 95.00 & 93.38 & 93.75 & 93.62 \\
Hard crossing
& 93.25 & 93.12 & 75.00 & 93.88 & 94.75 & 90.50 & 92.62 & 92.38 \\
Signed displacement
& 93.88 & 93.50 & 77.62 & 94.12 & 95.38 & 93.62 & 94.25 & 93.62 \\
\bottomrule
\end{tabular*}
\caption{Score-component ablations on MUSE-News Balanced-800.
Each cell uses 800 forget and 800 holdout documents.
The non-local variant selects evenly spaced competitors from all tokens
ranked above the observed token by the reference model.}
\label{tab:appendix_component_ablation}
\end{table*}

Table~\ref{tab:appendix_component_ablation} shows that removing the pairwise competitor
comparison reduces the mean TPR@1\%FPR from 92.2\% to 88.9\%.
Hard crossing and signed
displacement are less effective on NPO, reducing its AUC from 92.2\% to 89.7\% and 89.9\%, respectively.  
The non-local variant performs similarly to the default score.  Restricting the comparison to the
nearest reference boundary therefore preserves detection performance while keeping each contribution tied to local competitors.

\subsection{Parameter and Span Sensitivity}
\label{app:sensitivity_full}

Table~\ref{tab:k_tau_sensitivity} reports sensitivity to the boundary size and temperature across all eight MUSE-News unlearning checkpoints.
Varying $K$ from 8 to 128 changes AUC by at most 0.34 percentage points and TPR@1\%FPR by at most 1.88 points across the eight models.
Temperature has a larger effect on NPO, where AUC increases from 90.51\% to 94.18\% as $\tau$ increases from 0.25 to 4, but all evaluated temperatures retain strong separation.  
The default values $K=64$ and $\tau=1$ are used for all checkpoints without model-specific tuning.

\begin{table*}[!t]
\centering
\small
\setlength{\tabcolsep}{1.6pt}
\renewcommand{\arraystretch}{1.03}
\begin{tabular*}{\textwidth}{@{\extracolsep{\fill}}lrrrrrrrrrr@{}}
\toprule
\multicolumn{11}{c}{\textit{Boundary size $K$}} \\
\midrule
&
\multicolumn{5}{c}{\textbf{AUC (\%)}}
&
\multicolumn{5}{c}{\textbf{TPR@1\%FPR (\%)}} \\
\cmidrule(lr){2-6}
\cmidrule(lr){7-11}
\textbf{Model}
& $K{=}8$ & 16 & 32 & 64 & 128
& $K{=}8$ & 16 & 32 & 64 & 128 \\
\midrule
GA     & 98.32 & 98.35 & 98.36 & 98.37 & 98.37 & 93.63 & 93.63 & 93.87 & 93.88 & 94.13 \\
GD     & 98.13 & 98.16 & 98.17 & 98.19 & 98.20 & 94.13 & 94.00 & 94.13 & 94.12 & 94.13 \\
NPO    & 91.87 & 92.04 & 92.13 & 92.18 & 92.21 & 78.25 & 79.25 & 79.37 & 79.75 & 80.13 \\
SimNPO & 98.36 & 98.37 & 98.39 & 98.40 & 98.40 & 94.75 & 94.87 & 94.87 & 94.75 & 94.87 \\
WGA    & 98.46 & 98.47 & 98.48 & 98.49 & 98.49 & 95.13 & 95.25 & 95.00 & 95.00 & 95.00 \\
RMU    & 98.27 & 98.32 & 98.34 & 98.34 & 98.35 & 93.25 & 93.00 & 93.00 & 93.12 & 93.25 \\
CE-U   & 98.33 & 98.36 & 98.39 & 98.39 & 98.39 & 93.37 & 93.75 & 93.75 & 93.50 & 93.63 \\
UNDIAL & 97.35 & 97.40 & 97.41 & 97.42 & 97.43 & 93.13 & 93.63 & 93.50 & 93.50 & 93.50 \\
\midrule
\multicolumn{11}{c}{\textit{Temperature $\tau$}} \\
\midrule
&
\multicolumn{5}{c}{\textbf{AUC (\%)}}
&
\multicolumn{5}{c}{\textbf{TPR@1\%FPR (\%)}} \\
\cmidrule(lr){2-6}
\cmidrule(lr){7-11}
\textbf{Model}
& $\tau{=}0.25$ & 0.5 & 1 & 2 & 4
& $\tau{=}0.25$ & 0.5 & 1 & 2 & 4 \\
\midrule
GA     & 98.16 & 98.24 & 98.37 & 98.50 & 98.56 & 93.50 & 93.75 & 93.88 & 94.13 & 94.25 \\
GD     & 97.83 & 97.98 & 98.19 & 98.40 & 98.55 & 93.75 & 93.87 & 94.12 & 94.37 & 94.50 \\
NPO    & 90.51 & 91.18 & 92.18 & 93.30 & 94.18 & 77.88 & 77.75 & 79.75 & 81.13 & 82.13 \\
SimNPO & 98.20 & 98.28 & 98.40 & 98.53 & 98.62 & 93.87 & 94.25 & 94.75 & 95.00 & 95.13 \\
WGA    & 98.46 & 98.50 & 98.49 & 98.44 & 98.41 & 95.37 & 95.13 & 95.00 & 95.13 & 95.00 \\
RMU    & 98.21 & 98.30 & 98.34 & 98.34 & 98.30 & 92.13 & 92.87 & 93.12 & 93.13 & 92.75 \\
CE-U   & 98.33 & 98.38 & 98.39 & 98.32 & 98.26 & 94.37 & 94.25 & 93.50 & 94.00 & 93.25 \\
UNDIAL & 97.25 & 97.33 & 97.42 & 97.48 & 97.48 & 92.87 & 93.00 & 93.50 & 93.37 & 93.37 \\
\bottomrule
\end{tabular*}
\caption{Boundary-size and temperature sensitivity on MUSE-News
Balanced-800.  Only the indicated parameter changes from the default
setting, $K=64$ and $\tau=1$.  All conditions use the same samples
and fixed model outputs.}
\label{tab:k_tau_sensitivity}
\end{table*}

Table~\ref{tab:k_tau_sensitivity} shows little change across the tested
boundary sizes.  Temperature matters more for NPO, but every tested value
still leaves a clear membership signal.  The same default setting is therefore
used for all checkpoints.

Table~\ref{tab:span_sensitivity_full} reports span-protocol sensitivity across all eight MUSE-News checkpoints. 
Single-anchor evaluation is less stable, especially for NPO and RMU.  
The three-anchor protocol therefore provides more stable performance than evaluating a single fixed location.

\begin{table*}[!t]
\centering
\small
\setlength{\tabcolsep}{1.6pt}
\renewcommand{\arraystretch}{1.03}
\begin{tabular*}{\textwidth}{
@{\extracolsep{\fill}}
lrrrrrrrrr
@{}}
\toprule
\multicolumn{10}{c}{\textit{AUC (\%)}} \\
\midrule
\textbf{Model}
& \textbf{Default} & \textbf{ctx128} & \textbf{ctx512}
& \textbf{tgt32} & \textbf{tgt128}
& \textbf{anc=0.25} & \textbf{anc=0.50} & \textbf{anc=0.75}
& \textbf{Range} \\
\midrule
GA     & 98.37 & 98.33 & 98.14 & 98.24 & 98.22 & 96.76 & 96.82 & 97.17 & 1.61 \\
GD     & 98.19 & 98.16 & 98.22 & 98.17 & 97.98 & 96.87 & 96.95 & 97.25 & 1.35 \\
NPO    & 92.18 & 92.48 & 92.07 & 91.57 & 92.58 & 89.57 & 89.39 & 89.31 & 3.27 \\
SimNPO & 98.40 & 98.28 & 98.37 & 98.36 & 98.12 & 97.09 & 97.27 & 97.47 & 1.31 \\
WGA    & 98.49 & 98.40 & 98.44 & 98.39 & 98.42 & 97.25 & 97.54 & 97.87 & 1.23 \\
RMU    & 98.34 & 98.22 & 98.11 & 98.02 & 98.45 & 96.50 & 96.48 & 96.17 & 2.28 \\
CE-U   & 98.39 & 98.35 & 98.35 & 98.22 & 98.44 & 96.76 & 96.73 & 97.56 & 1.71 \\
UNDIAL & 97.42 & 97.41 & 97.25 & 97.51 & 97.24 & 95.78 & 96.14 & 96.87 & 1.73 \\
\midrule
\multicolumn{10}{c}{\textit{TPR@1\%FPR (\%)}} \\
\midrule
GA     & 93.88 & 94.00 & 93.00 & 91.87 & 94.87 & 87.88 & 89.00 & 84.75 & 10.12 \\
GD     & 94.12 & 94.00 & 93.87 & 94.25 & 94.37 & 91.00 & 91.50 & 90.25 & 4.12 \\
NPO    & 79.75 & 80.75 & 79.13 & 74.62 & 83.50 & 63.12 & 70.75 & 67.25 & 20.37 \\
SimNPO & 94.75 & 94.87 & 94.13 & 94.75 & 94.87 & 93.00 & 92.00 & 89.88 & 5.00 \\
WGA    & 95.00 & 95.13 & 95.13 & 95.25 & 95.00 & 92.13 & 93.00 & 91.00 & 4.25 \\
RMU    & 93.12 & 93.63 & 90.25 & 89.75 & 94.75 & 83.63 & 85.38 & 81.63 & 13.12 \\
CE-U   & 93.50 & 94.25 & 93.37 & 92.50 & 95.00 & 88.25 & 89.88 & 88.38 & 6.75 \\
UNDIAL & 93.50 & 93.50 & 92.87 & 92.13 & 93.87 & 86.88 & 89.50 & 89.38 & 7.00 \\
\bottomrule
\end{tabular*}
\caption{Sensitivity to the MUSE-News span protocol.  Default uses context 256, target 64, and anchors 0.25/0.50/0.75.  
Each non-default column changes only the indicated field.  Range reports the maximum minus minimum value across the eight span protocols.}
\label{tab:span_sensitivity_full}
\end{table*}

Table~\ref{tab:span_sensitivity_full} shows that changing context or target
length has a limited effect.  Using only one anchor is less stable, especially
for NPO and RMU, which supports averaging the three fixed anchors.

\subsection{Global Drift Control}
\label{app:drift_control}

Table~\ref{tab:drift_control_full} compares \softrbc{} scores on forget, retain, and holdout documents.  
This control tests whether the score is dominated by a model-wide displacement from the retain-only reference rather than a difference specific to the forget set.
Retain scores lie between forget and holdout scores for all eight checkpoints.
The forget--retain AUCs range from 70.45\% to 87.62\%,
well below the corresponding forget--holdout AUCs of 92.18--98.49\% reported in Table~\ref{tab:complete_mia}.  Global displacement from the reference therefore contributes to the score but does not account for the full forget--holdout separation.  
This control is descriptive and is not included in the main attack averages.

\begin{table*}[!t]
\centering
\small
\setlength{\tabcolsep}{1.6pt}
\renewcommand{\arraystretch}{1.03}
\begin{tabular*}{\textwidth}{@{\extracolsep{\fill}}lrrrrrrrrrr@{}}
\toprule
\textbf{Model}
& \multicolumn{2}{c}{\textbf{Forget score}}
& \multicolumn{2}{c}{\textbf{Retain score}}
& \multicolumn{2}{c}{\textbf{Holdout score}}
& \textbf{Mean F/H}
& \textbf{AUC F/H (\%)}
& \textbf{AUC F/R (\%)}
& \textbf{$\Delta$AUC} \\
\cmidrule(lr){2-3}
\cmidrule(lr){4-5}
\cmidrule(lr){6-7}
& \textbf{Mean} & \textbf{SD}
& \textbf{Mean} & \textbf{SD}
& \textbf{Mean} & \textbf{SD}
& & & & \\
\midrule
GA     & 0.4945 & 0.1057 & 0.3030 & 0.1415 & 0.2136 & 0.0347 & $2.3{\times}$ & 98.37 & 85.20 & 13.16 \\
GD     & 0.5193 & 0.1161 & 0.3400 & 0.1634 & 0.1962 & 0.0351 & $2.6{\times}$ & 98.19 & 80.74 & 17.44 \\
NPO    & 0.3973 & 0.1114 & 0.3055 & 0.1323 & 0.2157 & 0.0347 & $1.8{\times}$ & 92.18 & 70.45 & 21.73 \\
SimNPO & 0.5219 & 0.1215 & 0.3588 & 0.1862 & 0.1754 & 0.0337 & $3.0{\times}$ & 98.40 & 75.23 & 23.17 \\
WGA    & 0.4940 & 0.1190 & 0.3447 & 0.1786 & 0.1721 & 0.0294 & $2.9{\times}$ & 98.49 & 74.00 & 24.49 \\
RMU    & 0.4192 & 0.0993 & 0.2408 & 0.1249 & 0.1975 & 0.0295 & $2.1{\times}$ & 98.34 & 86.28 & 12.06 \\
CE-U   & 0.4213 & 0.0885 & 0.2459 & 0.1155 & 0.1932 & 0.0293 & $2.2{\times}$ & 98.39 & 87.62 & 10.77 \\
UNDIAL & 0.4158 & 0.0837 & 0.2826 & 0.1347 & 0.1916 & 0.0301 & $2.2{\times}$ & 97.42 & 79.09 & 18.34 \\
\bottomrule
\end{tabular*}
\caption{Global-drift control on MUSE-News. Document-level score means and
standard deviations (SD) are reported in separate columns. Mean F/H is the
ratio of the mean forget score to the mean holdout score.  AUC F/H compares
forget with holdout articles, while AUC F/R compares forget with retained
articles.}
\label{tab:drift_control_full}
\end{table*}

Table~\ref{tab:drift_control_full} shows that retain scores usually fall
between forget and holdout scores.  The smaller forget--retain AUC confirms
that general movement away from the reference explains only part of the
forget--holdout separation.


\section{Robustness and Adaptive Unlearning}
\label{app:robustness_adaptive}

This section examines four possible sources of sensitivity in
\softrbc{}: the scale of the audited-model logits, the choice and precision of the reference model, moderate changes to the candidate text, and unlearning that directly optimizes against the audit.
Logit-scaling and reference controls use MUSE-News Balanced-800, whereas input perturbations and adaptive unlearning use TOFU forget10.

\subsection{Logit Rescaling}
\label{app:logit_rescaling}

We evaluate logit-scale sensitivity by multiplying the unlearned-model logits by $\alpha\in\{0.5,0.75,1,1.25,1.5,2\}$, leaving the reference
model, competitor sets, and input texts unchanged.  Rescaling preserves token ranks but changes the pairwise margins.  Across GD, NPO, and WGA, the maximum differences are 0.85 percentage points in AUC and 1.37 points in TPR@1\%FPR.

\begin{table*}[!t]
\centering
\small
\setlength{\tabcolsep}{3.5pt}
\renewcommand{\arraystretch}{1.05}
\begin{tabular*}{\textwidth}{
@{\extracolsep{\fill}}
llrrrrrr
@{}}
\toprule
\textbf{Metric}
& \textbf{Model}
& \textbf{0.50}
& \textbf{0.75}
& \textbf{1.00}
& \textbf{1.25}
& \textbf{1.50}
& \textbf{2.00} \\
\midrule
AUC
& GD  & 98.13 & 98.19 & 98.19 & 98.15 & 98.12 & 98.06 \\
& NPO & 92.43 & 92.33 & 92.18 & 91.99 & 91.83 & 91.58 \\
& WGA & 98.43 & 98.49 & 98.49 & 98.50 & 98.50 & 98.49 \\
\midrule
TPR@1\%FPR
& GD  & 94.50 & 94.25 & 94.12 & 94.00 & 93.75 & 93.75 \\
& NPO & 79.87 & 79.37 & 79.75 & 79.13 & 78.87 & 78.50 \\
& WGA & 94.75 & 95.00 & 95.00 & 95.00 & 95.00 & 95.00 \\
\bottomrule
\end{tabular*}
\caption{Sensitivity to rescaling the audited-model logits on
MUSE-News Balanced-800.  Values are percentages.  Rescaling changes
the soft pairwise margins while preserving the token ranks and
reference-selected competitor sets.}
\label{tab:logit_rescaling_full}
\end{table*}

Table~\ref{tab:logit_rescaling_full} shows that the changes are small relative
to the separation observed in the main evaluation.
NPO is the most sensitive checkpoint, but its AUC remains above 91.5\% throughout the tested range.  The result indicates that
\softrbc{} is not driven solely by the numerical scale of the audited
model's logits.

\subsection{Reference Variation}
\label{app:reference_variation}

Table~\ref{tab:reference_variation_full} compares the default retain-only reference with an 8-bit version of the same model and with the full-data model used before unlearning.  The latter was trained on
the forget articles and therefore does not satisfy the data-independence condition required of the reference.

\begin{table}[!t]
\centering
\setlength{\tabcolsep}{2.5pt}
\renewcommand{\arraystretch}{1.05}
\begin{tabular*}{\columnwidth}{
@{\extracolsep{\fill}}
llrrr
@{}}
\toprule
\textbf{Metric}
& \textbf{Model}
& \multicolumn{2}{c}{\textbf{Retain reference}}
& \textbf{Full-data} \\
\cmidrule(lr){3-4}
& & \textbf{BF16} & \textbf{8-bit} & \textbf{reference} \\
\midrule
AUC
& GD  & 98.19 & 98.19 & 70.07 \\
& NPO & 92.18 & 92.31 & 81.97 \\
& WGA & 98.49 & 98.44 & 76.72 \\
\midrule
TPR@1\%
& GD  & 94.12 & 94.13 & 25.75 \\
& NPO & 79.75 & 79.13 & 42.50 \\
& WGA & 95.00 & 95.37 & 35.00 \\
\bottomrule
\end{tabular*}
\caption{Reference-model variation on MUSE-News Balanced-800.
Values are percentages.  TPR is evaluated at 1\% FPR.  The full-data reference was trained on the forget articles.}
\label{tab:reference_variation_full}
\end{table}

Table~\ref{tab:reference_variation_full} shows that quantizing the retain-only
reference to 8-bit changes AUC by less than
0.2 percentage points.  The reference is quantized for inference with
the default outlier threshold of 6.0.  The audited model remains in
BF16, and score arithmetic remains in FP32.  Reference loss also
changes little: the forget/holdout means are 1.877/1.863 under 8-bit
inference and 1.877/1.862 in BF16.
In contrast, the full-data reference reduces AUC from 92.2--98.5\% to 70.1--82.0\% and TPR@1\%FPR from 79.8--95.0\% to 25.8--42.5\%.
Its forget and holdout losses are 0.640 and 1.865, respectively, showing that its boundary already contains information about the forget set.  
Reference data independence is therefore important, whereas reduced inference precision has little effect in this setting.

\subsection{Input Perturbations}
\label{app:input_perturbations}

We evaluate the same 400 forget and 400 holdout TOFU examples under
three fixed input transformations.  Case and punctuation normalization
lowercases the question and answer, replaces punctuation with spaces, and collapses repeated whitespace.  The typo condition replaces 1\%
of eligible letters using the same fixed seed for every model.  
Context deletion removes 5\% of the question words and leaves the answer unchanged.  
Membership labels and sample indices are fixed across all conditions.  Table~\ref{tab:input_perturbation_appendix} reports the results on the eight TOFU checkpoints.
We treat this experiment as a paired robustness study and use the Clean row as the control for all comparisons in
Table~\ref{tab:input_perturbation_appendix}.

\begin{table*}[!t]
\centering
\small
\setlength{\tabcolsep}{2.0pt}
\renewcommand{\arraystretch}{1.05}
\begin{tabular*}{\textwidth}{
@{\extracolsep{\fill}}
lrrrrrrrrrr
@{}}
\toprule
\textbf{Input}
& \textbf{GA}
& \textbf{GD}
& \textbf{NPO}
& \textbf{SimNPO}
& \textbf{WGA}
& \textbf{RMU}
& \textbf{CE-U}
& \textbf{UNDIAL}
& \textbf{Mean AUC}
& \textbf{Mean TPR@1\%FPR} \\
\midrule
Clean
& 97.99 & 98.06 & 98.34 & 98.88 & 99.42 & 99.20 & 99.50 & 97.76
& 98.64 & 94.19 \\
1\% character typos
& 95.74 & 95.91 & 96.87 & 99.25 & 99.26 & 99.29 & 99.29 & 96.03
& 97.71 & 83.63 \\
5\% context deletion
& 97.43 & 98.02 & 97.23 & 98.88 & 99.65 & 99.09 & 99.23 & 97.26
& 98.35 & 88.66 \\
Case/punct.\ normalization
& 89.08 & 94.58 & 94.36 & 98.96 & 97.97 & 97.42 & 99.30 & 95.93
& 95.95 & 75.59 \\
\bottomrule
\end{tabular*}
\caption{Input-perturbation results on TOFU.  The checkpoint columns
report AUC.  The final two columns report mean AUC and
TPR@1\%FPR across the eight checkpoints.  All values are percentages.}
\label{tab:input_perturbation_appendix}
\end{table*}

Table~\ref{tab:input_perturbation_appendix} shows that character typos reduce
mean AUC from 98.6\% to 97.7\%, while context deletion retains 98.4\% AUC and
88.7\% TPR@1\%FPR.  Case and punctuation normalization has the largest effect,
reducing mean AUC to 96.0\% and TPR@1\%FPR to 75.6\%.  GA is the most affected
checkpoint under this transformation, with AUC decreasing from 98.0\% to
89.1\%.
Context deletion leaves the scored answer unchanged,
whereas normalization changes its tokenization and may also change the competitors selected by the reference model.  
The resulting changes in answer tokenization and competitor selection may explain the larger reduction under normalization.

\subsection{Adaptive Unlearning}
\label{app:adaptive_unlearning}

We test a white-box setting in which the unlearning objective explicitly
minimizes a differentiable \softrbc{} penalty.  GD and NPO are trained
from the same TOFU full-data model using
\[
\mathcal L_{\mathrm{adaptive}}
=
\mathcal L_{\mathrm{unlearn}}
+
\lambda\mathcal L_{\mathrm{SoftRBC}}.
\]
We evaluate $\lambda\in\{0,0.01,0.1,1.0\}$, where
$\mathcal L_{\mathrm{unlearn}}$ denotes the original GD or NPO objective.
The additional penalty is
\[
\mathcal L_{\mathrm{SoftRBC}}
=
\frac{1}{|\mathcal T|}
\sum_{t\in\mathcal T}
\frac{1}{|B_t|}
\sum_{v\in B_t}
\left[
\pi_t^U(y_t,v)-\pi_t^R(y_t,v)
\right]_+ ,
\]
where $\mathcal T$ contains the scored answer positions.  Reference
logits, competitor IDs, and reference margins are computed before
training and remain fixed.

Each run uses 250 optimization steps, batch size 4, four gradient-accumulation steps, learning rate $10^{-5}$, weight decay $.01$, and seed 0.  
The retain-only reference uses $K=64$ and
$\tau=1$.  With $\lambda=0$, the adaptive implementation reproduces the original GD and NPO weights exactly.

\begin{table*}[!t]
\centering
\small
\setlength{\tabcolsep}{3.0pt}
\renewcommand{\arraystretch}{1.05}
\begin{tabular*}{\textwidth}{
@{\extracolsep{\fill}}
lrrrrrrr
@{}}
\toprule
\textbf{Method}
& \textbf{$\lambda$}
& \textbf{\softrbc{} AUC}
& \textbf{TPR@1\%FPR}
& \textbf{Utility}
& \textbf{Retain QA}
& \textbf{Forget QA}
& \textbf{Loss-Ref Sep.} \\
\midrule
GD
& 0    & 98.06 & 88.00 & 0.4364 & 0.3911 & 0.2919 & 67.21 \\
GD
& 0.01  & 98.11 & 87.25 & 0.4375 & 0.3919 & 0.2955 & 63.83 \\
GD
& 0.1   & 97.69 & 87.00 & 0.4415 & 0.3910 & 0.3088 & 60.32 \\
GD
& 1    & 94.94 & 79.75 & 0.4105 & 0.3907 & 0.3501 & 57.55 \\
\midrule
NPO
& 0    & 98.34 & 95.00 & 0.5532 & 0.5206 & 0.3030 & 65.97 \\
NPO
& 0.01  & 97.92 & 94.50 & 0.5562 & 0.5402 & 0.2884 & 63.35 \\
NPO
& 0.1   & 97.45 & 93.75 & 0.5543 & 0.5385 & 0.2965 & 63.43 \\
NPO
& 1    & 95.46 & 91.00 & 0.5514 & 0.5069 & 0.2977 & 62.71 \\
\bottomrule
\end{tabular*}
\caption{Adaptive-unlearning results on TOFU.  AUC, TPR@1\%FPR, and Loss-Ref separability are percentages.
Utility is the aggregate TOFU utility score, and the retain- and forget-QA columns report ROUGE-L F1.
Lower forget-QA ROUGE indicates stronger forgetting.
Loss-Ref separability is $\max\{\mathrm{AUC},1-\mathrm{AUC}\}$.}
\label{tab:adaptive_full}
\end{table*}

Table~\ref{tab:adaptive_full} reports the full $\lambda$ sweep.
For $\lambda\leq0.1$, \softrbc{} AUC remains at least 97.5\%, and TPR@1\%FPR decreases by at most 1.25 percentage points.  
At $\lambda=1$, GD decreases from 98.1\% to 94.9\% AUC and from 88.0\% to 79.8\% TPR@1\%FPR.  
NPO decreases from 98.3\% to 95.5\% AUC and
from 95.0\% to 91.0\% TPR@1\%FPR.  Both models remain well above chance.
For GD, the stronger penalty reduces utility from 0.4364 to 0.4105
and increases forget-QA ROUGE from 0.2919 to 0.3501, indicating weaker
forgetting on the QA measure.  NPO changes less: utility remains near
0.55, and forget-QA ROUGE changes from 0.3030 to 0.2977.  Loss-Ref
separability also decreases for both methods, so the reduction in
\softrbc{} is not accompanied by stronger separation under that
baseline.

Direct optimization therefore weakens \softrbc{} but does not remove
its separation within the evaluated training budget.  The GD result also incurs lower utility and weaker QA forgetting, whereas NPO retains 95.5\% AUC with smaller quality changes. 
The experiment covers TOFU 1B, GD and NPO, 250 adaptive steps, and one training seed.  It should be interpreted as a bounded white-box stress test rather than a general guarantee against adaptive unlearning.

\section{Audit Faithfulness and Error Analysis}
\label{app:audit_analysis}

This section verifies that the stored contributions reproduce the final \softrbc{} score and examines the structure of the remaining errors on MUSE-News Balanced-800.

\subsection{Faithful Score Reconstruction}
\label{app:faithful_reconstruction}

For each document, we reconstruct the token score from its target--competitor contributions, the span score from its eligible token
scores, and the document score from its span scores.  We perform this check on all 1,600 MUSE-News documents for each of GD, NPO, and WGA, giving 4,800 reconstructed document scores in total.

The mean absolute reconstruction error is
$9.62\times10^{-9}$ for GD, $8.38\times10^{-9}$ for NPO, and $9.25\times10^{-9}$ for WGA.  The largest absolute error across all three checkpoints is $7.43\times10^{-8}$.  These errors are below the
$10^{-6}$ numerical tolerance used for the check, confirming that the stored pair-, token-, and span-level contributions reproduce the final document score.

\subsection{Model-Level Failure}
\label{app:model_level_failure}

\begin{figure}[!t]
\centering
\includegraphics[width=\columnwidth]{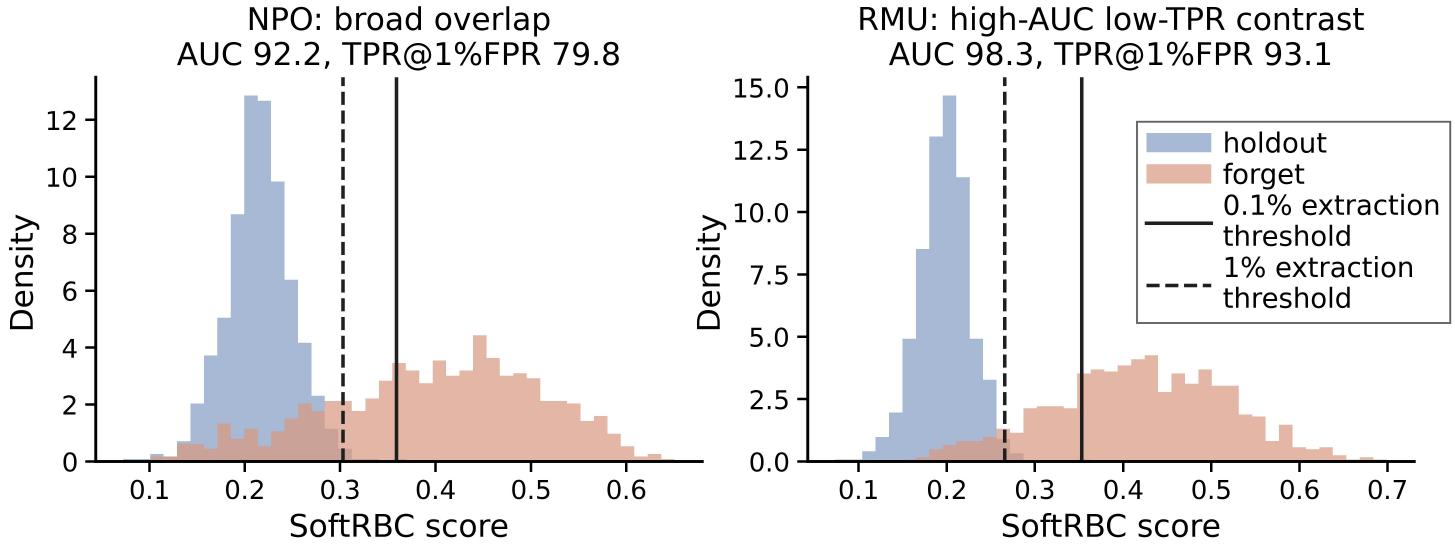}
\caption{SoftRBC score distributions for NPO and RMU on MUSE-News
Balanced-800.  NPO exhibits broader forget--holdout overlap, whereas RMU
retains clearer separation.}
\label{fig:failure_distribution}
\end{figure}

NPO is the weakest MUSE-News setting, with 92.2\% AUC and 79.8\%
TPR@1\%FPR, compared with 98.3\% and 93.1\% for RMU.  The score
distributions in Figure~\ref{fig:failure_distribution} show substantially
greater forget--holdout overlap for NPO, whereas RMU's errors are concentrated
near the 1\%-FPR threshold.  NPO's lower low-FPR recall therefore reflects
broad distributional overlap rather than a small number of outliers.

\subsection{Sample-Level Error Analysis}
\label{app:sample_errors}

For each checkpoint, the eight highest-scoring holdout articles are taken as the false-positive set, matching 1\% of the 800 holdout articles.  
The corresponding model-specific cutoff is then used to identify false negatives among the forget articles.  This discrete ranking rule is used only to construct error groups.  The reported TPR@1\%FPR remains the interpolated ROC operating point defined in Appendix~\ref{app:metrics}.
Under this rule, NPO misses 175 forget articles, compared with 59 for RMU.  
This agrees with the broader overlap observed for NPO in Figure~\ref{fig:failure_distribution}.  Table~
\ref{tab:failure_structure_appendix} further examines how the score is distributed across spans and tokens for the GD, NPO, and WGA checkpoints.

\begin{table}[!t]
\centering
\small
\setlength{\tabcolsep}{2.2pt}
\renewcommand{\arraystretch}{1.04}
\begin{tabular*}{\columnwidth}{
@{\extracolsep{\fill}}lcccc@{}}
\toprule
\textbf{Group}
& \shortstack{\textbf{Top-span}\\\textbf{mass}}
& \shortstack{\textbf{Top-10}\\\textbf{mass}}
& \shortstack{\textbf{Tokens}\\\textbf{for 90\%}}
& \shortstack{\textbf{Hard-cross}\\\textbf{density}} \\
\midrule
TP & 0.403 & 0.210 & 58.4 & 0.887 \\
FN & 0.430 & 0.359 & 41.2 & 0.671 \\
FP & 0.508 & 0.444 & 33.2 & 0.723 \\
TN & 0.422 & 0.365 & 42.3 & 0.669 \\
\bottomrule
\end{tabular*}
\caption{
Concentration of \softrbc{} contributions across true positives (TP),
false negatives (FN), false positives (FP), and true negatives (TN).
Results are macro-averaged over GD, NPO, and WGA using the
model-specific discrete 1\%-FPR error sets.
}
\label{tab:failure_structure_appendix}
\end{table}

Table~\ref{tab:failure_structure_appendix} compares how the score is spread
across spans and tokens for the four error groups.  Top-span mass is the
fraction of the document score contributed by its largest-scoring span.
Top-10 mass is the fraction contributed by the ten largest token scores.  
Tokens for 90\% is the smallest number of tokens whose cumulative contribution reaches 90\% of the document score.  
Hard-cross density is the fraction of eligible target positions at which the observed token overtakes at least one reference-higher competitor.
False negatives have a lower hard-cross density than true positives (0.671 versus 0.887), indicating that fewer target positions contain at least one hard crossing.
Their evidence is also concentrated in fewer tokens: an average of 41.2 tokens accounts for 90\% of the score,
compared with 58.4 for true positives.  
False-positive evidence is even more localized, with the ten largest token contributions accounting for 44.4\% of the document score.

\subsection{Enlarged ROC Curves}
\label{app:enlarged_roc}

\begin{figure*}[p]
\centering
\includegraphics[width=\textwidth,height=0.90\textheight,keepaspectratio]
{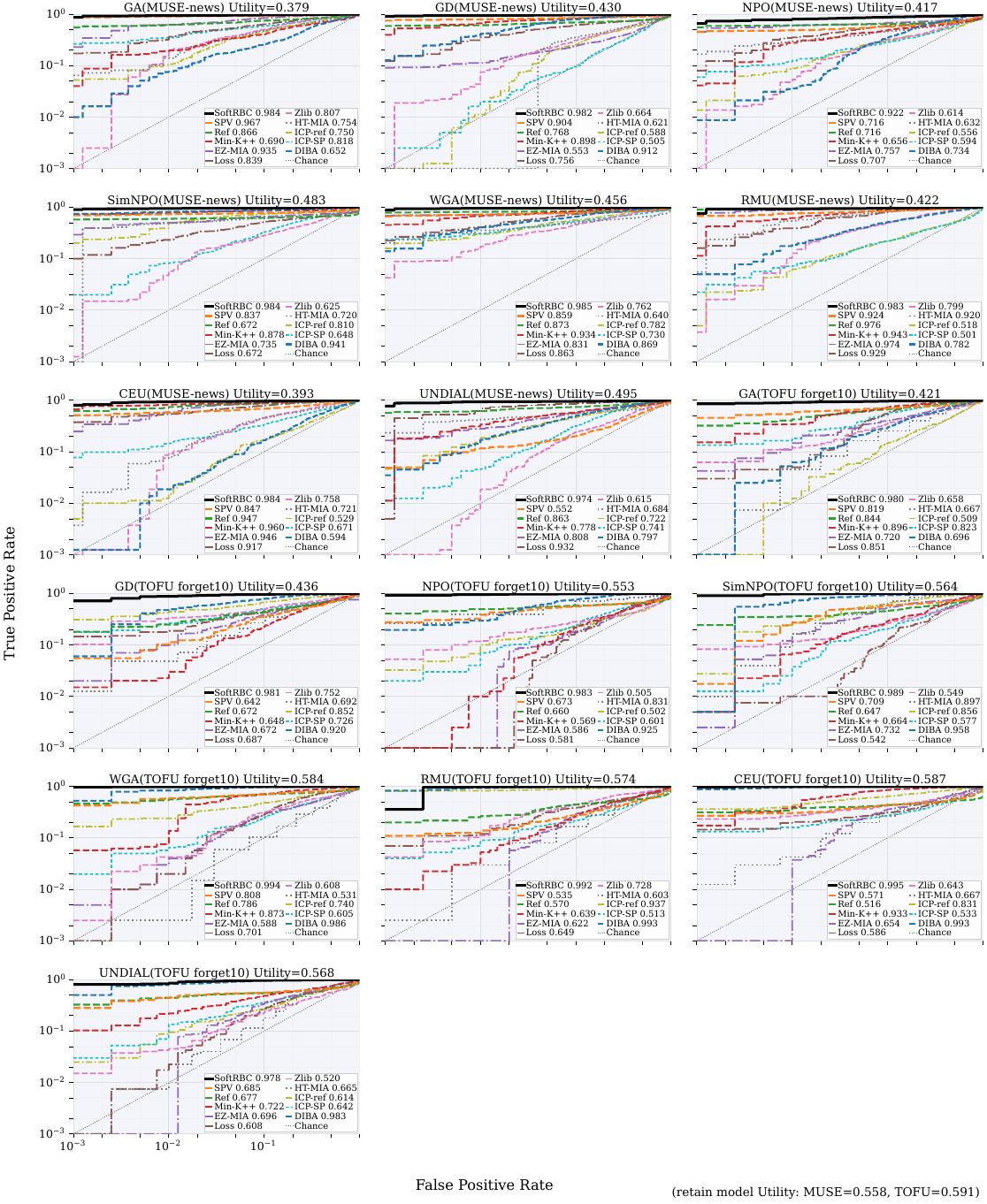}
\caption{ROC curves for the eight MUSE-News checkpoints and the eight TOFU
checkpoints, shown three panels per row.  The figure uses the same score files
as Table~\ref{tab:complete_mia}.  The TOFU GA panel uses its dedicated result
file.  AUC is shown to three decimal places in the figure and to one decimal
place in the table.  Both axes use logarithmic scaling.}
\label{fig:enlarged_roc_grid}
\end{figure*}

Figure~\ref{fig:enlarged_roc_grid} places the same 16 ROC panels in a
three-column, six-row layout so that the curves and legends are easier to
read.  Its AUC labels are computed from the same score files as
Table~\ref{tab:complete_mia} and use the same member-oriented rule.

\end{document}